\documentclass[a4paper,11pt,dvipsnames,final]{article}
\usepackage{import}
\usepackage{Preamble}

\emailAdd{andrew.d.rolph@gmail.com}

\title{
Bisecting Centaurs: Two-Dimensional dS Holography from One-Dimensional $T\overline{T}$
}
\date{}
\author[a]{Andrew Rolph}
\affiliation[a]{Vrije Universiteit Brussel (VUB) and The International Solvay Institutes, Pleinlaan 2, B-1050 Brussels, Belgium}

\abstract{
We construct a holographic dual of dS JT gravity with a timelike boundary. We do so by applying the one-dimensional $T\bar{T}$ formalism to a centaur model: a dilaton gravity theory with on-shell geometries which are asymptotically AdS$_2$ with dS$_2$ interiors. Solving the $T\bar{T}$ flow equation brings the boundary in until it encloses only the dS interior. 
The boundary dual is Schwarzian quantum mechanics coupled to worldline gravity with an einbein potential fixed by the boundary value of the dilaton.
We calculate the centaur contribution to the $T\bar{T}$-deformed partition function, which starts imaginary and becomes real when the boundary enters the dS region. There it matches to all perturbative orders the independently calculated Hartle-Hawking wavefunction of dS JT gravity at finite cutoff, which is a non-trivial check that the duality holds beyond the semiclassical limit. 
}

\begin{document}

\maketitle

\section{Introduction}
De Sitter (dS) spacetime, unlike anti-de Sitter (AdS) spacetime, has no timelike asymptotic boundary on which a putative dual theory can naturally live. There are, broadly speaking, two approaches to overcoming this difficulty. In dS/CFT~\cite{Strominger:2001pn, Anninos:2011ui}, the dual theory lives on the spacelike asymptotic boundary (future/past infinity $\mathcal{I}^\pm$), at the cost of non-unitarity.
In \textit{static patch holography}, an observer's static patch is the bulk dual, which is natural since 
cosmological horizons are observer-dependent. 
In these proposals, the boundary dual lives either on the observer's worldline~\cite{Anninos:2011af, Anninos:2017hhn}, or the static patch's stretched horizon~\cite{Susskind:2021omt,Susskind:2021dfc,Susskind:2021esx}. 

Besides these, other approaches to dS holography include (see~\cite{Galante:2023uyf,Muhlmann:2026oeh} for recent reviews): the dS/dS correspondence~\cite{Alishahiha:2004md, Gorbenko:2018oov}, double-scaled SYK~\cite{Susskind:2021esx,Susskind:2022dfz,Narovlansky:2023lfz}, Cauchy slice holography~\cite{Araujo-Regado:2025elv}, and the complex Liouville string~\cite{Collier:2025lux}.

Holographic duals should be able to reproduce the key properties of dS gravity~\cite{Anninos:2012qw}. These include a microscopic accounting of the finite cosmological horizon entropy $S_{\text{dS}}=A_{\text{dS}}/4G_N \hbar$~\cite{Gibbons:1977mu}, the worldline Green functions with their $SL(2,R)$ symmetry~\cite{Anninos:2011af}, and the chaotic properties of dS horizons.%
\footnote{What the chaotic properties of dS horizons are is a current source of contention: shockwave calculations have found the dS horizon to be maximally chaotic~\cite{Aalsma:2020aib}, to scramble ``hyperfast"~\cite{Susskind:2021esx}, and to ``anti-scramble"~\cite{Cui:2026bcd, Chen:2026boh,Harlow:2026pwe} (in tension with the gravitational path integral calculating a trace~\cite{Chen:2026boh}).}

We will derive our dS gravity boundary dual using \textit{one-dimensional holographic $\TTbar$}. The original two-dimensional $\TTbar$ is an irrelevant yet integrable deformation of 2d QFTs with many remarkable properties~\cite{Zamolodchikov:2004ce,Smirnov:2016lqw,Cavaglia:2016oda,Dubovsky:2012wk}. When $\TTbar$ is applied to a holographic CFT$_2$, the deformed theory is dual to AdS$_3$ gravity with Dirichlet boundary conditions at finite radial cutoff~\cite{McGough:2016lol}.  
Holographic $\TTbar$ was then generalised to higher dimensions, and to include bulk matter~\cite{Taylor:2018xcy,Hartman:2018tkw}. Then, in~\cite{Gross:2019ach,Gross:2019uxi}, we developed the one-dimensional $\TTbar$ prescription: the flow of the boundary theory that brings two-dimensional dilaton gravity (including JT gravity) to finite radial cutoff. Dilaton gravity with a finite cutoff has since been further studied in~\cite{Iliesiu:2020zld,Stanford:2020qhm,Griguolo:2021wgy,Ferrari:2024kpz,Chaudhuri:2024yau,Ferrari:2024ndr,Griguolo:2025kpi}, including some non-trivial matches with the $\TTbar$-deformed boundary theory. 

A $\TTbar$-based approach to dS holography has three attractive features: 
\begin{itemize}
	\item The input is a seed theory dual to gravity in an asymptotically AdS spacetime (where holography is best understood), and the output is a derived theory dual to dS. 
	\item It produces an off-shell Lagrangian, which allows us to calculate boundary correlators.
	\item In 0+1d, we get a map $H = f(H_0)$ between seed and deformed Hamiltonians. This gives us an exact and explicit map between dS$_2$ states and seed states.
\end{itemize}
	
The most developed realisation of the $\TTbar$ approach to dS holography is $\TTbar + \Lambda_2$~\cite{Gorbenko:2018oov, Coleman:2021nor, Torroba:2022jrk, Silverstein:2024xnr, Batra:2024kjl}. There, one first uses standard 2d $\TTbar$ to bring the AdS$_3$ boundary close enough to a BTZ black hole that it is indistinguishable from a dS static patch horizon, then one adds a cosmological constant term to the boundary deformation, which builds up a dS$_3$ static patch. Within this framework, the dS microstates are dressed CFT states of the seed theory whose entropy matches the Gibbons-Hawking entropy, including log corrections~\cite{Coleman:2021nor}. This approach has since been extended to dS$_4$~\cite{Silverstein:2024xnr} and to include bulk matter~\cite{Batra:2024kjl}.

Our approach also uses $\TTbar$, but we will be working in fewer bulk dimensions, namely two, which has some advantages.
Firstly, the cutoff surface can reach the dS region. In bulk spacetime dimensions $D\geq3$, for asymptotically AdS spacetimes obeying the null energy condition, no inflating dS region is causally accessible from the AdS boundary~\cite{Freivogel:2005qh}.	
This is why, in $\TTbar + \Lambda_2$, the dS region has to be built from nothing by turning on the boundary cosmological constant. For us, we can $\TTbar$-deform until the cutoff surface reaches the boundary of the dS$_2$ region, and beyond.
Secondly, we have more calculational control in 2d than in 3d gravity, and more in quantum mechanics than in field theories. Also, in 1d $\TTbar$, the map between quantities (Hamiltonians, partition functions, correlators) in the seed and deformed theories is known and exact~\cite{Gross:2019ach,Gross:2019uxi}. As an example of this degree of control, we will calculate the exact quantum partition function of a $\TTbar$-deformed boundary theory, and match it to an all-orders bulk result in dS JT gravity. 

Our bulk theory is a \textit{centaur model}. These are 2d dilaton gravity theories with Euclidean on-shell geometries that are asymptotically AdS$_2$ with dS$_2$ regions in the interior, studied in~\cite{Anninos:2017hhn, Anninos:2018svg, Anninos:2022hqo,Anninos:2020cwo}.%
\footnote{See also~\cite{Anninos:2022ujl,Begines:2026dqu,Koga:2026tqx} for higher dimensional centaur-like models.}
The particular model we will use has dilaton potential $U(\Phi) = - |\Phi|$, for which the on-shell \textit{centaur geometry} is the hyperbolic trumpet glued to a hemisphere. We bring in the boundary from infinity, through the AdS region, the ``AdS" leg of the flow, and into the dS region, the ``dS" leg of the flow. This corresponds to a flow in the boundary theory, with the 1d $\TTbar$ prescription telling us how to continuously deform the seed boundary theory (dual to the centaur model at infinite radial cutoff). 

This gives us our boundary Lagrangian for dS$_2$ JT gravity inside a wall with fixed boundary dilaton $\Phi_b <0$, the worldline theory
\bne I_E = \int_0^\beta du \left( \frac{C}{2} \left(  \frac{\phi'^2}{\sigma}+\sigma e^{2\phi} \right) + \frac{\sigma - \frac{1}{\sigma} -2}{8\lambda}\right), \qquad \text{with }  \sigma = \tau' e^{-\phi}, \quad \lambda = \frac{C}{4\Phi_b^2}, \ene
where $\sigma$ is an einbein, $\phi$ a Liouville field, $\tau$ a reparametrisation mode, $\lambda$ the $\TTbar$ deformation parameter, and $C$ a coupling constant. 
We derive this by solving the 1d $\TTbar$ flow equation onto the dS leg, taking the hyperbolic Schwarzian as the seed Lagrangian. 
This deformed Lagrangian is Schwarzian quantum mechanics coupled to worldline gravity with a $\lambda$-dependent potential. 

We also apply our $\TTbar$ formalism to derive the exact boundary partition function for the centaur model at finite cutoff. Our Lagrangian alone is insufficient to fix the partition function prefactor; we use the density of states and the exact $\TTbar$ map $H = f(H_0)$. When we bring the cutoff all the way inside the dS region, we find an exact match with an independent bulk result in finite-cutoff dS JT gravity, the expanding branch of the Hartle-Hawking wavefunction $\Psi_+$, calculated in~\cite{Iliesiu:2020zld}:
\bne Z_\lambda^{\text{centaur}} (\beta) = - \frac{1}{\pi} e^{S_0 - \Phi_b L} \Psi_+ (\Phi_b,L) ,\qquad \text{with } \frac{\beta}{C} = \frac{L}{|\Phi_b|}, \quad \frac{\lambda}{C} = \frac{1}{4\Phi_b^2}.\ene
Here $L$ is the proper length of the boundary, and $Z_\lambda^{\text{centaur}}$ the $\TTbar$-deformed partition function.
The $e^{S_0 - \Phi_b L}$ comes from the counterterm and topological term in our action.
This match is to all perturbative orders in $\beta/C$ and is a non-trivial check of the duality beyond the semiclassical approximation.

Our other results include:
\begin{itemize}
	\item The classical bulk thermodynamics of the centaur model at finite cutoff, including a sign change in the heat capacity as the boundary crosses the AdS/dS interface.%
	\footnote{The thermodynamics of dS with a timelike Dirichlet boundary was studied in~\cite{Banihashemi:2022jys, Svesko:2022txo}. Our classical bulk results for the thermodynamics and Brown-York energy of the centaur model at finite cutoff (Sec.~\ref{sec:FiniteThermo}) overlap and agree with~\cite{Aguilar-Gutierrez:2024nst}.}
\item The $\TTbar$-deformed energy spectrum, which matches the Brown-York energy on both legs of the $\TTbar$ flow.
\item The exact infinite-cutoff undeformed centaur partition function, which we need as the seed to calculate the finite-cutoff deformed partition function. We calculate it three independent ways: 
\begin{enumerate}
	\item Glueing the trumpet partition function~\cite{Saad:2019lba} to the hemisphere wavefunction.
	\item A fluctuation mode analysis of the AdS/dS interface, finding one negative mode and two ``tilt" zero modes.
	\item An application of the defect-gas density of states formula from~\cite{Turiaci:2020fjj}.
\end{enumerate}
\end{itemize}

All in all, our results provide a solvable model of dS$_2$ static patch holography with a timelike boundary.
We have an explicit boundary Lagrangian, and evidence that the duality holds beyond the semiclassical level.

The structure of the paper is as follows. In Sec.~\ref{sec:background_and_setup}, we review background material on two-dimensional dilaton gravity (including the centaur model), and one-dimensional $\TTbar$. In Sec.~\ref{sec:bulk_semiclassical}, we derive classical bulk properties of the centaur model at finite cutoff. In Sec.~\ref{sec:TTbar_flow}, we switch to the boundary side and derive and solve the $\TTbar$ flow of the boundary energy spectrum and action. In Sec.~\ref{sec:quantum_correspondence}, we derive the seed centaur quantum partition function, $\TTbar$-flow it, and match to an exact bulk calculation. We close with a discussion of future directions in Sec.~\ref{sec:future_work}.

\section{Background and setup} \label{sec:background_and_setup}

\subsection{Two-dimensional dilaton gravity}
The Euclidean action of asymptotically AdS$_2$ dilaton gravity is%
\footnote{For simplicity, we have rescaled the dilaton to absorb the gravitational coupling, and we are working in AdS length units, i.e. $\ell_{\text{AdS}} = 1$.}
\bne I_E = -\frac{1}{2} \int_M d^2 x \sqrt{g} (\Phi R - 2 U(\Phi)) -  \int_{\del M} d\tau \sqrt{h} \, \Phi (K-1) -S_0 \chi(M)  \label{eq:gdact} \ene
The topological term $S_0 \chi(M)$, where $\chi$ is the Euler characteristic, acts to suppress contributions to the path integral from high-genus geometries when $S_0 \gg 1$. All saddles considered in this paper will have disk topology with $\chi = 1$.
The boundary counterterm in~\eqref{eq:gdact} is the standard one for AdS$_2$ asymptotics with Dirichlet boundary conditions, which for us means holding fixed the boundary value of the dilaton $\Phi_b := \Phi|_{\del M}$ and the boundary proper length $L$.%
\footnote{We will assume throughout that $\Phi_b$ is constant on $\del M$. Our results can be generalised to non-constant $\Phi_b$ using the gravitational constraints~\cite{Iliesiu:2020zld, Maldacena:2019cbz}.}

The dilaton equation of motion for the action~\eqref{eq:gdact} is
\bne \begin{aligned}
R &= 2 U'(\Phi).  
\label{eq:R}
\end{aligned} \ene
So, to have AdS$_2$ asymptotics, the dilaton potential must asymptote to $U(\Phi) \sim - \Phi$ as $\Phi \to +\infty$. The simplest such potential is $U = -\Phi$; this is AdS JT gravity. 

This section's formulas are for a general dilaton potential, but from Sec.~\ref{sec:bulk_semiclassical} onwards we will focus on the \textit{centaur potential}~\cite{Anninos:2022hqo}
\bne U(\Phi) = - |\Phi|. \label{eq:centpot} \ene
For this potential, $R = -2 \sgn{\Phi}$, so, while it is still asymptotically AdS$_2$, it can also have regions of positive curvature. 

We will work in the following static gauge for the metric:
\bne ds^2  = N^2 (r) d\tau^2 + \frac{dr^2}{N^2 (r)}, \label{eq:Nmetri}\ene
where $N$ is the lapse function. 
In this gauge, the metric equations of motion are
\bne N^2 \Phi'' + N N' \Phi' + U = 0, \qquad  N N' \Phi' + U =0 . \label{eq:metricEoM2} \ene
So, the dilaton is linear: $N^2 \Phi''(r) = 0$. Our convention is 
\bne \Phi(r) = C r \label{eq:dilSol}.\ene
Thus, the classical dilaton is effectively a radial coordinate. 
The dilaton slope $C$ is dimensionful, positive, and controls the coupling strength in the boundary theory, with $C/\beta \gg1$ the semiclassical limit.

The lapse function solution to~\eqref{eq:metricEoM2} is
\bne \begin{aligned} N(\Phi)^2 &= W(\Phi) - W(\Phi_h) \\
&= \frac{\Phi |\Phi| - \Phi_h |\Phi_h|}{C^2} \qquad \text{for } U = -|\Phi|, 
\end{aligned} \label{eq:lapse}\ene
where $W$ is the integrated potential, defined as
\bne W(\Phi) := - \frac{2}{C^2} \int_0^\Phi d\Phi' U(\Phi') .\label{eq:Wdef}\ene
$\Phi_h$ denotes the horizon value of the dilaton, where $N(\Phi_h) = 0$. 
$\Phi = \Phi_h$ is the position of the bifurcation point of the horizon in the Lorentzian continuation of the metric.  
Smoothness of the Euclidean geometry at the $\Phi = \Phi_h$ horizon requires thermal periodicity $\tau \sim \tau + \beta_h$, where
\bne \begin{split} \beta_h &:= \frac{2\pi C}{|U(\Phi_h)|} \\
&= \frac{2\pi C}{|\Phi_h|} \qquad \text{for } U = -|\Phi| .\label{eq:tau_per} \end{split}\ene  

The last result we will need is the Brown-York stress tensor, which is
\bne \begin{split} E_{\text{bulk}} 
&= \Phi_b-CN(\Phi_b) \\
&= \Phi_b - \sqrt{\Phi_b |\Phi_b| - \Phi_h |\Phi_h|} \qquad \text{for } U = -|\Phi|. \label{eq:genBY}
\end{split}\ene

\subsection{One-dimensional $\TTbar$} \label{sec:TTbar}
Here we will review the relevant details of one-dimensional holographic $\TTbar$, as originally formulated in~\cite{Gross:2019ach,Gross:2019uxi}.
One-dimensional $\TTbar$ is a prescription for deriving the boundary theory dual to two-dimensional dilaton gravity at finite radial cutoff by deforming the infinite radial cutoff seed boundary theory.

The finite cutoff $\TTbar$-deformed boundary theory has a metric $\gamma_{\tau\tau}$, an inverse temperature $\beta$, and a $\TTbar$ deformation parameter $\lambda$.
The dictionary between bulk and boundary variables, expressed in dimensionless form, is
\bne \gamma_{\tau\tau} = \frac{C^2}{\Phi_b^2}h_{\tau\tau} ,\quad  \frac{\beta}{C} = \frac{L}{|\Phi_b|}, \quad \frac{\lambda}{C} = \frac{1}{4\Phi_b^2}, \quad \eta = \sgn(\Phi_b) . \label{eq:dict}\ene
The second equality is implied by the first. 
We need $\eta$ because $\lambda$ alone does not tell us whether the bulk cutoff surface is at $\Phi = |\Phi_b|$ or $-|\Phi_b|$. 

This dictionary is arbitrary, to an extent, but with our choice, the boundary metric $\gamma$ stays finite as $\Phi_b \to \infty$, and $\lambda$ matches the standard convention for 2d $\TTbar$ when a higher-dimensional uplift exists.%
\footnote{We will stick with our dictionary~\eqref{eq:dict}, but some alternative and reasonable choices for dictionary entries are:
\begin{itemize}
\item $\gamma_{\tau\tau} = h_{\tau\tau}$. This avoids the issue that the boundary metric $\gamma_{\tau\tau} = \frac{C^2}{\Phi_b^2}h_{\tau\tau}$ diverges when $\Phi_b \to 0$, which causes issues if not treated carefully. The downside is that $h_{\tau\tau}$ diverges in the infinite cutoff limit $\Phi_b \to \infty$.
\item $\lambda/C = 1/\Phi_b$. This removes the need to keep track of $\eta = \sgn(\Phi_b)$ and for the $\TTbar$ flow to have two legs. The role of $\eta$ is played by $\sgn(\lambda)$. The AdS leg becomes $\lambda >0$, and the dS leg $\lambda <0$. The main downside is the difficulty of comparing results to the existing $\TTbar$ literature.
\end{itemize}}

\paragraph{Lagrangian and Hamiltonian flow equations.} The $\TTbar$ flow of the Euclidean boundary action of two-dimensional dilaton gravity is%
\footnote{The denominator in~\eqref{eq:Iflow} has $\eta/2$ rather than the $1/2$ in~\cite{Gross:2019ach}, because we relate bulk and boundary energies by $E = |r_c| E_{\text{bulk}}$, where $r_c = \Phi_b/C$ is the cutoff radius, whereas~\cite{Gross:2019ach} use $E = r_c E_{\text{bulk}}$ since they only consider $r_c >0$.}
\bne
\del_\lambda I_E = \int d\tau \sqrt{\gamma} \,\frac{T^2- \frac{1+\mathcal{U}(\lambda)}{16\lambda^2}}{\eta/2-2\lambda T}, \qquad \mathcal{U}(\lambda):= \frac{U(\Phi_b)}{\Phi_b} \bigg|_{\Phi_b = \frac{\eta}{2}\sqrt{\frac{C}{\lambda}} } \label{eq:Iflow}
\ene
with $T := T^\tau_\tau$ the stress tensor (which only has one component). For the centaur potential~\eqref{eq:centpot}, $\mathcal{U} = -\eta$.
The $\TTbar$-deformed theory dual to dilaton gravity with finite boundary dilaton $\Phi_b$ is the solution to~\eqref{eq:Iflow} with the initial condition $I_E(\lambda)|_{\lambda = 0} = I_{0,E}$, which is the boundary action with infinite cutoff $\Phi_b = \infty$; the \textit{seed theory}.

All quantities in this paper with a ``$0$" subscript, such as $I_{0,E}$, denote quantities in the seed theory, with the exception of the topological entropy $S_0$. Boundary quantities without subscripts are those of the deformed theory. 

To bring the bulk cutoff surface to negative $\Phi_b$, we have to first flow $\lambda$ from zero to infinity on the $\eta = +1$ leg, then back down to finite $\lambda$ on the $\eta = -1$ leg. 

To briefly explain how~\eqref{eq:Iflow} is derived, it is the Hamilton-Jacobi equation of the bulk on-shell action rewritten using the radial Hamiltonian constraint and then translated to boundary quantities~\cite{McGough:2016lol,Hartman:2018tkw,Gross:2019ach}. 

The Hamiltonian and Lagrangian flow equations are essentially the same, because $H$ and $L_E$ are Legendre-conjugate. This is true in any dimension; what is special about (0+1) dimensions is that the stress tensor has only one component and \textit{is} the Hamiltonian, in the sense that $T(q,\dot q) = H(q,\del L/\del \dot q)$. This means that, in $(0+1)$d, the Hamiltonian flow equation is the following function of $H$ alone:
\bne \del_\lambda H = \frac{H^2 - (1+\mathcal{U}(\lambda))/16\lambda^2}{\eta/2 - 2\lambda H} \label{eq:HFlow} \ene
Solutions to \eqref{eq:HFlow} are of the form $H = f(H_0)$, where $H_0 := H(\lambda)|_{\lambda = 0}$ is the seed Hamiltonian.
So, under the flow, the energy eigenvalues of the theory change but the eigenstates do not.

Although~\eqref{eq:HFlow} is derived from the classical bulk Hamilton-Jacobi equation, we take $\hat H = f(\hat H_0)$ as the definition of the exact quantum theory, with $\hat H$ acting on the same Hilbert space as the seed Hamiltonian $\hat H_0$.%
\footnote{There are no operator ordering ambiguities in $\hat H=f(\hat H_0)$ because $\hat H_0$ commutes with itself.}

We will use these results in Sec.~\ref{sec:TTbar_flow} to derive the boundary energy spectrum and Lagrangian dual to the centaur model at finite cutoff.

\paragraph{Deformed partition function.} Given a map $E = f(E_0)$ from a seed energy spectrum to a deformed one, the seed and deformed partition functions are related by the following integral transform: 
\bne Z (\beta) = \int_0^\infty d\beta' \, \cK (\beta,\beta') Z_0 (\beta'). \label{eq:partK}\ene
The kernel is defined through its action on the seed partition function's Boltzmann factor:
\bne \int_0^\infty d\beta' \cK(\beta,\beta') e^{-\beta' E} = e^{-\beta f(E)}.  \ene
Thus, the kernel is the following inverse Laplace transform: 
\bne \cK (\beta,\beta') = \frac{1}{2\pi i} \int_{-i\infty}^{i\infty} dE e^{-\beta f(E) + \beta' E} . \label{eq:kernelDef}\ene
We will use these results in Sec.~\ref{sec:quantum_correspondence} to derive the exact boundary quantum partition function for the centaur model at finite cutoff.

\section{The classical centaur} \label{sec:bulk_semiclassical}
In this section, we will give bulk derivations of the classical properties of the centaur model at finite cutoff.

\subsection{Centaur geometry and dilaton profile}

Consider two-dimensional dilaton gravity with the centaur potential $U = - |\Phi|$. We call this the \textit{centaur model}. 
Since $R = -2\sgn\Phi$, because of the dilaton equation of motion~\eqref{eq:R}, saddle geometries in the centaur model are negatively curved ($R = -2$) where $\Phi >0$ and positively curved ($R = +2$) where $\Phi <0$. 
The locus $\Phi = 0$ is an \textit{interface} that separates regions of opposite curvature.
$R$ is discontinuous across $\Phi =0$, but it is not singular; there is no thin shell there. 

The interface is a geodesic. To show this, we take the metric equation of motion
\bne \nabla_\mu \nabla_\nu \Phi - g_{\mu\nu} \square \Phi - g_{\mu\nu} U(\Phi) = 0, \label{eq:metricEoM} \ene
and double-contract it with the unit normal $n^\mu$ of a $\Phi = 0$ level set. This shows that the level set's curvature is
\bne \begin{split} K = - \frac{U (\Phi)}{n^\mu \del_\mu \Phi }\bigg|_{\Phi = 0}
\label{eq:geodeq}	
\end{split}	\ene
which equals zero for $U = -|\Phi|$.%
\footnote{$|\nabla \Phi| \neq 0$ on the interface, except when $\Phi_h = 0$, i.e. when the interface and horizon coincide.} 

\begin{figure}
\centering
\includegraphics[width=0.4\linewidth]{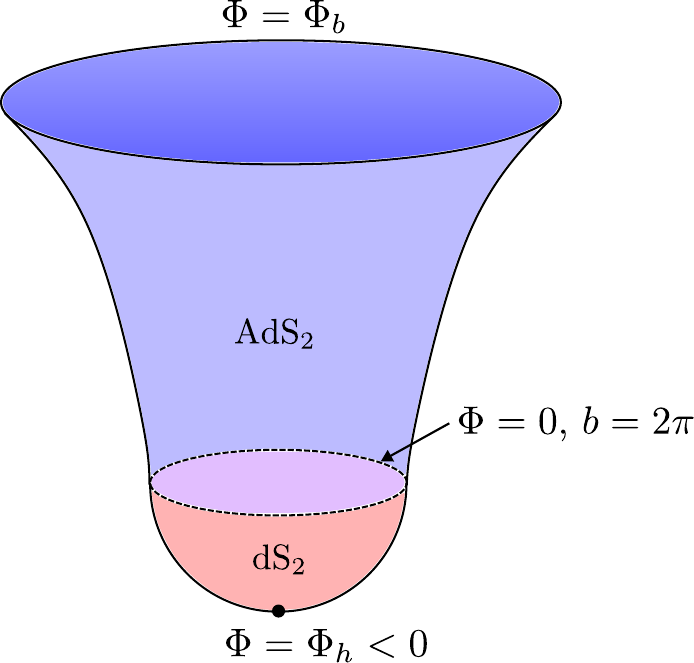}
\caption{The centaur geometry: a unit-radius hemisphere glued to a hyperbolic trumpet with a $b = 2\pi$ geodesic boundary.}
\label{fig:centaurgeometry}
\end{figure}

So, the interface must join the geodesic boundaries of a unit hemisphere and a hyperbolic trumpet with $b = 2\pi$. This is the \textit{centaur geometry}, shown in Fig.~\ref{fig:centaurgeometry}. This is the only on-shell solution of the centaur model with an interface and $\chi = 1$.%
\footnote{There are also multi-holed hyperbolic surfaces, such as the pair-of-pants geometry, which, if we cap off their geodesic boundaries with hemispheres, have $\chi =1$. However, there is no on-shell dilaton solution on these geometries. The equations of motion require that $\epsilon^{\mu\nu} \del_\nu \Phi$ is a Killing vector field, and these geometries do not have one; they do not have the trumpet's $U(1)$ isometry group. 
}
The centaur model also has on-shell solutions without interfaces -- no positively curved regions -- with $\Phi >0$ everywhere; for $\chi =1$, the only solution is the hyperbolic disk. 

The formulas for the metric and dilaton profile,~\eqref{eq:dilSol} and~\eqref{eq:lapse}, are the same for the centaur and disk solutions. What the solutions differ by is the sign of their horizon dilaton value: $\Phi_h <0$ for the centaur, and $\Phi_h >0$ for the disk. 

The relation between $\Phi_h$ and boundary energy at infinite radial cutoff ($\Phi_b \to \infty$) is
\bne E_0 = \frac{\Phi_h |\Phi_h|}{2C} . \label{eq:phihE} \ene
So, the centaur is a negative energy state, and the disk a positive energy one.

\subsection{Finite cutoff on-shell action and thermodynamics}\label{sec:FiniteThermo}

In the centaur model, we impose Dirichlet boundary conditions, fixing the boundary dilaton $\Phi_b$ and proper length $L$. 
To take the infinite cutoff limit while keeping the on-shell geometry fixed, we take $\Phi_b \to \infty$ while keeping $\beta_h = L/N(\Phi_b)$ fixed. We will from now on be working at finite $\Phi_b$.

\subsubsection{The flow}
The dilaton range for the centaur solution is $\Phi \in [-|\Phi_h|,\Phi_b]$. 
Suppose we continuously decrease $\Phi_b$ from infinity, while keeping $\beta_h$ fixed.
While $\Phi_b>0$, the finite-cutoff on-shell centaur geometry is a hemisphere glued to a truncated hyperbolic trumpet. We call this the \textit{AdS leg} of the flow, when $\eta = \sgn(\Phi_b) = +1$. The boundary passes through the interface at $\Phi_b = 0$, and, when $\Phi_b< 0$, the only on-shell geometry is a spherical cap subregion of the hemisphere, centred on the horizon. We call this the \textit{dS leg} of the flow, when $\eta = \sgn(\Phi_b) = -1$.

\begin{figure}
\centering
\includegraphics[width=0.7\linewidth]{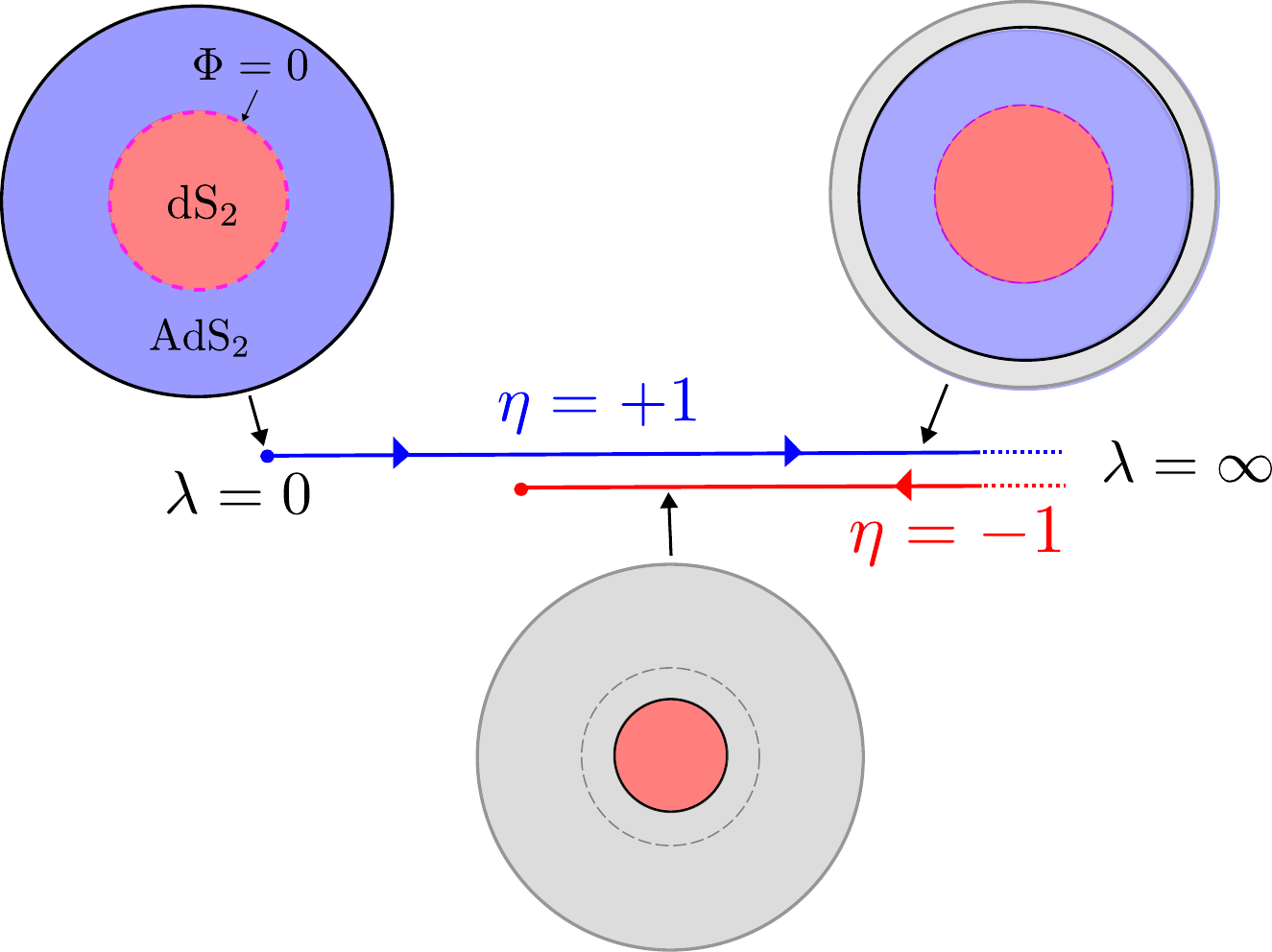}
\caption{The first ($\eta = +1$) and second ($\eta = -1$) legs of the boundary $\TTbar$ flow, and the corresponding on-shell finite-cutoff centaur geometry. The boundary cutoff moves progressively deeper along the flow, first through the AdS$_2$ region, then through the dS$_2$ region. On the second leg, the $\TTbar$-deformed boundary theory is dual to dS$_2$ gravity at finite cutoff.}
\label{fig:defflow}
\end{figure}

On the boundary, the $\TTbar$ flow has two separate legs, with $\eta$ telling us which leg we are on. On the first ``AdS" leg, we set $\eta = +1$ in the flow equation (of the Lagrangian, energy spectrum, partition function, etc.) and flow from $\lambda = 0$ to $+\infty$. This corresponds to taking $\Phi_b$ from $+\infty$ to zero in the bulk. On the second ``dS" leg, we set $\eta = -1$ in the flow equation and bring $\lambda$ back down from infinity to a finite value. In the bulk, this corresponds to bringing $\Phi_b$ down to a finite, negative value. The procedure is illustrated in Fig.~\ref{fig:defflow}. 

The length of the $\Phi = \Phi_b$ boundary curve has proper length
\bne L^2 = 4\pi^2 \left(\eta\frac{\Phi_b^2}{\Phi_h^2} - \sgn(\Phi_h)\right).\ene
So, for the centaur geometry, $L >2\pi$ on the AdS leg, $L =2\pi$ at the interface, and $L < 2\pi$ on the dS leg. For the disk geometry, $L \to 0$ as the boundary curve approaches the horizon at $\Phi = \Phi_h >0$, and the dS leg is never reached; the disk ceases to be a real on-shell solution before $\Phi_b$ reaches zero.

\textbf{Black hole vs cosmological horizon.} The behaviour of the dilaton near the horizon in the centaur geometry determines whether it is cosmological or black hole-type.
Consider a static patch in the near-Nariai limit of Schwarzschild-de Sitter. This patch is bounded by both a cosmological horizon and a black hole horizon.
In this geometry, the area of transverse radial spheres increases towards the cosmological horizon, and decreases towards the black hole horizon. 
In the dimensional reduction of the Euclidean continuation of near-Nariai (see~\cite{Maldacena:2019cbz} for the connection to dS JT gravity), the geometry becomes an $S^2$ with the horizons at antipodal points, and the area of the transverse sphere becomes the dilaton, so the dilaton is minimised at the black hole horizon, and maximised at the cosmological horizon. 

For the centaur model, for $\Phi <0$, the dilaton potential is identical to that of dS JT gravity.
The hemisphere in the centaur saddle (see Fig.~\ref{fig:centaurgeometry}) is the black hole half of the $S^2$ discussed above, with the cosmological half replaced by the AdS hyperbolic cylinder. We know that it is a black hole-type horizon (in the sense described above), because the dilaton is minimised there and maximised at the AdS boundary. This means that when we $\TTbar$ deform onto the dS leg in the centaur model, the bulk region enclosed by the wall is the black hole patch of dS$_2$. This is an issue for addressing questions about the cosmological horizon with our model.

It is possible to have a cosmological horizon in the centaur geometry, but only with non-standard AdS boundary conditions~\cite{Anninos:2022hqo}.
Alternatively, by adding a constant to the centaur potential, it is possible enlarge the dS region of the centaur geometry~\cite{Anninos:2022hqo}, and so move the AdS/dS interface closer to the cosmological horizon, but the cosmological horizon is still excised from the geometry.

\subsubsection{On-shell action}

The bulk term in the action of the centaur model vanishes on-shell, because the dilaton potential is homogeneous of degree one (so $\Phi U' = U$). 
Neither the dS cap nor the $\Phi = 0$ interface contributes to the on-shell action. For the boundary action, we use that the $\Phi = \Phi_b$ boundary curve has total extrinsic curvature
\bne \int_{\del M} K = \sqrt{\sgn(\Phi_b)(L^2 + \sgn(\Phi_h) 4\pi^2 )}. \ene
The disk saddle has $\sgn(\Phi_h) = +1$, and the centaur saddle has $\sgn(\Phi_h) = -1$.
The full on-shell action is
\bne \begin{split} \log Z^{\text{on-shell}} = S_0 +  \Phi_b\left (\sqrt{\sgn(\Phi_b)(L^2+ \sgn(\Phi_h)4\pi^2 )} - L \right ) 
\end{split}
\label{eq:onshZ}
\ene
We can translate~\eqref{eq:onshZ} to boundary variables using~\eqref{eq:dict}. We get
\bne  \log Z^{\text{on-shell}} - S_0 = \frac{\eta}{4\lambda}\left ( \sqrt{\eta (\beta^2 + \sgn (\Phi_h) 16\pi^2 \lambda C)} - \beta   \right) = \frac{\eta}{4\lambda} (\beta_h - \beta) \label{eq:Zonsh}. \ene

At infinite cutoff, the on-shell action becomes
\bne \lim_{\lambda \to 0} \log Z^{\text{on-shell}}\big|_{\eta = 1} = S_0 + \sgn(\Phi_h)\frac{2\pi^2 C}{\beta} . \label{eq:ZonsP}\ene 
This matches the standard on-shell action for the disk in AdS JT gravity when $\Phi_h > 0$, and the trumpet with $b=2\pi$ when $\Phi_h <0$, as expected. 

\paragraph{Temperatures.} 
$\beta_h = L/N(\Phi_b)$ is the period of the bulk Killing time $\tau$, fixed by smoothness of the horizon, whereas $\beta = CL/|\Phi_b|$ is the boundary inverse temperature, which is the Tolman inverse temperature rescaled by the factor relating the bulk and boundary clocks in~\eqref{eq:dict}.
The two temperatures are related by
\bne \beta_h^2 = \eta(\beta^2 + 16\pi^2 \lambda C \sgn\Phi_h). \label{eq:betarel} \ene
The two temperatures coincide when $\lambda = 0$.
Varying $\lambda$ while keeping $\beta_h$ fixed corresponds to keeping the bulk on-shell geometry fixed as we move the cutoff boundary. The boundary inverse temperature $\beta$ changes in this case. If we instead hold $\beta$ fixed as we vary $\lambda$, then the bulk on-shell geometry changes along the flow. 

\subsubsection{Thermodynamics}
From the on-shell action~\eqref{eq:Zonsh}, we can calculate various thermodynamic quantities of the centaur model saddles at finite cutoff. 
The energy calculated from the partition function is
\bne E = - \del_\beta \log Z^{\text{on-shell}}  = \frac{1}{4\lambda}\left(\eta - \frac{\beta}{\beta_h}\right) \label{eq:canonE} \ene
This matches the Brown-York energy~\eqref{eq:genBY}, which we rewrite here in the form
\bne  E_{\text{bulk}}(\Phi_b) = |\Phi_b| \left(\eta- \sqrt{\eta - \frac{2 C E_0}{\Phi_b^2}}\right) \label{eq:BYeqR}\ene
In Sec.~\ref{sec:Eflow}, we will show that~\eqref{eq:BYeqR} matches the $\TTbar$-deformed boundary spectrum. 

The entropy is 
\bne S = (1-\beta\del_\beta)\log Z^{\text{on-shell}} = S_0 + 2\pi \Phi_h. \label{eq:entropy} \ene
As expected, this matches the classical horizon entropy. 
This entropy becomes negative at a sufficiently negative horizon dilaton value, $2\pi \Phi_h< -S_0$, an indication of where the semiclassical approximation breaks down.

The heat capacity at constant volume is
\bne C_{V} = \beta^2 \del_\beta^2 \log Z^{\text{on-shell}} = \frac{\eta\beta^2 \Phi_h^3}{2\pi C^2} \label{eq:Capac} \ene
This is positive when $\eta \Phi_h >0$. So, at infinite cutoff, the disk saddle is thermodynamically stable, and the centaur saddle is unstable in the canonical ensemble. As we deform the theory and decrease $\Phi_b$, the cutoff surface reaches the dS/AdS interface. Then $\eta$ flips sign, and the centaur becomes stable. This is similar to how Schwarzschild black holes become stable when placed inside a York cavity~\cite{York:1986it}. 

\paragraph{Saddle competition.}
Note that, from~\eqref{eq:tau_per}, for a given $\beta_h$, there are two classical saddles with horizons at $\Phi_h = \pm 2\pi C/\beta_h$; these are the disk and centaur geometries.
From~\eqref{eq:ZonsP}, the disk saddle dominates over the centaur saddle in the canonical ensemble, because it has lower free energy.

The full partition function at fixed $\beta$ receives contributions from both the centaur and disk saddle geometries.
We will isolate the \textit{centaur sector}: those states in the seed theory with $E_0 <0$. This is possible because the centaur and $E_0 >0$ (AdS$_2$ black hole) sectors do not mix under the 1d $\TTbar$ flow, since the energy eigenstates do not change. Also, the flow itself selects this sector, in the sense that only states with $E_0 <0$ have real deformed energies at the start of the dS leg. The bulk counterpart is that the disk geometry is not on-shell when $\Phi_b <0$. The energies of disk states become complex, because the cutoff surface has passed through their horizons. 

\section{$\TTbar$-flow of the boundary energy spectrum and action} \label{sec:TTbar_flow}
\subsection{Deformed energy spectrum} \label{sec:Eflow}
The $\TTbar$-flow of the energy spectrum is~\eqref{eq:HFlow} with $\mathcal{U} = -\eta$.
This has the following pair of solutions
\bne E_{\pm} = \frac{\eta \pm \sqrt{\eta - 8 \lambda c_{\eta,\pm}}}{4\lambda}  \label{eq:ESol0}.\ene 
$c_{\eta,\pm}$ are the four integration constants for the two legs $\eta = \pm1$ and two solution branches.
We determine which solution branch to use and fix the integration constants through the initial condition $E|_{\lambda = 0} = E_0$, and a matching condition where the two legs of the flow join:%
\footnote{Note that $\lim_{\lambda \to \infty} E = 0$, but this is an artefact of our rescaling of the boundary clock. The dimensionless energy $\beta E = L E_{\text{bulk}}$ stays finite in this limit. 
} 
\bne \lim_{\lambda \to \infty} \left ( \frac{E|_{\eta = +1}}{E|_{\eta = -1}} \right ) = 1 . \label{eq:MatBC} \ene

The result is
\bne E = \frac{\eta - \sqrt{\eta - 8 \lambda E_0}}{4\lambda} . \label{eq:ESol}\ene 
As $\lambda$ increases along the AdS leg, the deformed energies of states with $E_0 >0$ become complex when $\lambda = \frac{1}{8E_0}$, which corresponds to $\Phi_b = \Phi_h$ (where the cutoff surface hits the black hole horizon). At $\lambda = \infty$, only the centaur states ($E_0 <0$) have real deformed energies, and these also become complex when we flow back down the dS leg to $\lambda = \frac{1}{8|E_0|}$, again corresponding to the cutoff surface hitting the (dS) horizon.

Eq.~\eqref{eq:ESol} matches the Brown-York energy spectrum~\eqref{eq:BYeqR}, after rescaling by $|r_c|$ to account for the difference in bulk and boundary clocks (see~\eqref{eq:dict}). 

\paragraph{Smooth centaur potentials and universality.}
Our dS$_2$ boundary dual theory ought to be insensitive to how it is embedded within the centaur model. In particular, the deformed boundary theory on the dS leg should be insensitive to the precise form of the dilaton potential in the interface region. 
Indeed, the flow equations~\eqref{eq:Iflow} and~\eqref{eq:HFlow} depend only on $U(\Phi_b)$, the local value of the potential, and are therefore insensitive to the potential in the interface region on the dS and AdS legs.

Suppose we smoothed out the kink in $U = -|\Phi|$ to $U_{\epsilon} (\Phi) = -f_\epsilon(\Phi)$ for $|\Phi| \leq \epsilon$,
where $f_\epsilon$ is some smooth interpolation. This gives the AdS/dS interface a finite thickness. Now consider the deformed boundary Hamiltonian for a general dilaton potential, which is~\cite{Gross:2019ach}
\bne H = \frac{\eta - \sqrt{4\lambda C W\left(\Phi_b \right) - 8 \lambda H_0}}{4\lambda}\bigg|_{\Phi_b = \frac{\eta}{2}\sqrt{\frac{C}{\lambda}}} \label{eq:HgenU} \ene
where $W$ is the integrated potential defined in~\eqref{eq:Wdef}, normalised such that $H \to H_0$ as $\lambda \to 0$
(for the centaur potential, we have $4\lambda C W(\Phi_b) = \eta$ and~\eqref{eq:HgenU} reduces to~\eqref{eq:ESol}). For the smoothed centaur potential $U_\epsilon$, $W$ is unaffected for $\Phi_b > \epsilon$ and shifted by some constant for $\Phi_b < - \epsilon$. This constant can be absorbed by a small shift $H_0 \to H_0 + \Delta$ in~\eqref{eq:HgenU}, where
\bne \Delta = \frac{1}{C} \int^{\epsilon}_{-\epsilon} d\Phi (f_{\epsilon}(\Phi) - |\Phi|) .\ene

So, on the dS leg ($\Phi_b < -\epsilon$), smoothening out the centaur potential effectively only shifts the seed energies; this shift corresponds to the energy carried by the interface as measured by the AdS boundary. 

\subsection{Deformed Lagrangian}
To determine the $\TTbar$-deformed Lagrangian, we need a flow equation and a seed Lagrangian.
The Lagrangian flow equation for the centaur model is~\eqref{eq:Iflow} with $\mathcal{U} = -\eta$:
\bne \del_\lambda L_E = \frac{T^2 - (1-\eta)/16\lambda^2}{\eta/2 - 2\lambda T}. \label{eq:lagr_flow} \ene
The $(1-\eta)/16\lambda^2$ term is non-zero on the dS leg only, analogously to how in $\TTbar + \Lambda_2$ the cosmological constant term is non-zero only on the second leg of that flow~\cite{Gorbenko:2018oov}.

The seed centaur Lagrangian is the trumpet Schwarzian~\cite{Saad:2019lba}:
\bne \begin{split} L_{0,E} &= -C \Sch \left(\tanh\frac{\tau}{2},u \right) + C \left ( \frac{\tau''}{\tau'} \right )' \\
&= \frac{C}{2}\left(\left( \frac{\tau''}{\tau'} \right)^2+ \tau'^2 \right)
\label{eq:seedLE} \end{split} \ene
where
\bne \Sch(\tau,u) := \left( \frac{\tau''}{\tau'} \right)' - \frac{1}{2}\left(\frac{\tau''}{\tau'}\right)^2 .\label{eq:SchDef} \ene
The Schwarzian~\eqref{eq:SchDef} is third order in derivatives, and we have added a total derivative in~\eqref{eq:seedLE} to make the Lagrangian second order. This is an intermediate step towards making it first order, because that is what our solution method needs.%
\footnote{
Adding total derivative terms to the seed Lagrangian does not change the stress tensor, so the Lagrangian flow equation~\eqref{eq:Iflow} is unaffected, since it depends on the Lagrangian only through its stress tensor.
Therefore, a total derivative term added to a seed Lagrangian simply propagates through to the deformed Lagrangian, unaffected by the flow.} 

\paragraph{Solution method.} 
We use that, given any pair of seed and deformed Hamiltonians related by $H = f(H_0)$, the corresponding seed and deformed Euclidean Lagrangians are related by
\bne 
\boxed{L_E(q,q') 
=  \ext_\sigma \left[ \sigma L_{0,E} \left(q,\frac{q'}{\sigma}\right) - \left( \sigma H_0 - f(H_0)\right) \bigg |_{H_0 = (f')^{-1}(\sigma)}\right]} 
\label{eq:flowL0}\ene

This is derived by taking two Legendre transformations of the deformed Lagrangian:%
\footnote{The unusual sign in the formula $L_E(q, q') = \ext_p (p q' + H(p,q))$ comes from our using Euclidean Lagrangians and momenta.
}
\bne \begin{split} L_E(q, q') 
&= \ext_p (p q' + f(H_0(p,q))) \\
&= \ext_\sigma \left[ \sigma \ext_p \left(p \frac{ q'}{\sigma} + H_0 (q,p)\right) - \tilde{f}(\sigma) \right]\\
&=\ext_\sigma \left[ \sigma L_{0,E} \left(q,\frac{q'}{\sigma}\right) - \tilde{f}(\sigma)\right]. 
\end{split} \label{eq:flowL}\ene
In the second line we replaced $f$ with its Legendre transform $\tilde{f}$:
\bne f(H_0) = \ext_\sigma (\sigma H_0 - \tilde{f}(\sigma)) \quad \Leftrightarrow \quad \tilde{f}(\sigma) := \left( \sigma H_0 - f(H_0)\right) \bigg |_{H_0 = (f')^{-1}(\sigma)}. \label{eq:Gdef} \ene
The $\sigma$ variable is Legendre-dual to $H_0$. We call $\sigma$ an einbein, because the term $\sigma L_{0,E}(q, q'/\sigma)$ is how one couples a non-gravitational Lagrangian to the worldline metric $ds^2 = \sigma^2 du^2$, though $\sigma$ is not pure gauge in~\eqref{eq:flowL0} when $\tilde{f}$ is nonlinear. 

The formula~\eqref{eq:flowL0} assumes that $f'$ is invertible. When $f'$ is not invertible, then the solution to the Lagrangian flow equation develops branches. For the centaur model, $f'$ is invertible, so we will not have to deal with this complication.

\paragraph{Deformed centaur Lagrangian.} 
For the centaur model, $f$ is~\eqref{eq:ESol}, and $\tilde{f}$ is, using~\eqref{eq:Gdef},
\bne \tilde{f}(\sigma) = \frac{\eta \sigma + \sigma^{-1} - 2\eta}{8\lambda}. \label{eq:Gcent} \ene

To apply~\eqref{eq:flowL}, we need to write the seed Lagrangian~\eqref{eq:seedLE} in first-order form,
so we introduce a Lagrange multiplier $\omega$ to rewrite~\eqref{eq:seedLE} as
\bne \begin{split} L_{0,E} 
&= \frac{C}{2} \left ( {\phi'}^2 + e^{2\phi} \right) + \omega (\tau' - e^{\phi}) \label{eq:seedL}. \end{split}\ene

Applying~\eqref{eq:flowL} to~\eqref{eq:seedL}, we get
\bne \begin{split} 
L_E &= \ext_\sigma \left[  \frac{C}{2} \left( \sigma^{-1} \phi'^2+\sigma e^{2\phi} \right) + \omega (\tau' - \sigma e^\phi) - \frac{\eta \sigma + \sigma^{-1} -2\eta}{8\lambda}\right]. 
\label{eq:defoLL} \end{split} \ene
Here $\omega$ is still a Lagrange multiplier, though now enforcing $\sigma = {\tau'} e^{-\phi}$, so we can eliminate it and get 
\bne \boxed{L_E = \frac{C}{2} \left( \sigma^{-1} \phi'^2+\sigma e^{2\phi} \right) - \frac{\eta \sigma + \sigma^{-1} -2\eta}{8\lambda}, \qquad \text{with } \sigma = \tau' e^{-\phi}.} \label{eq:defoLL2} \ene
There is no more extremisation to do after imposing the constraint.
Furthermore, we can use this $\omega$-constraint to eliminate one field, and different choices give the Lagrangian in different forms. In any of its forms, our boundary dual to dS$_2$ gravity with $\Phi_b$ fixed is the deformed Lagrangian with $\eta$ set to $-1$ and $\lambda/C$ to $1/4\Phi_b^2$.

\paragraph{Two-field form.}
Let us eliminate the einbein $\sigma$ from~\eqref{eq:defoLL2} using the constraint.
The resulting deformed Euclidean Lagrangian is
\bne L_E = - \frac{(e^\phi -\eta \tau')^2 + (\eta -1)\tau'^2}{8\lambda \tau' e^\phi} + \frac{C}{2} \frac{e^{\phi}}{\tau'} (\phi'^2 + \tau'^2).  \label{eq:DefoL} \ene
This Lagrangian has stress tensor
\bne T^u_u = L_E - \phi' \del_{\phi'} L_E - \tau' \del_{\tau'} L_E =  \frac{1}{4\lambda} \left (\eta - \frac{e^\phi}{\tau'} \right ) . \label{eq:stress}\ene
One can confirm that this is a solution to~\eqref{eq:Iflow}. 

Here are some checks of~\eqref{eq:DefoL}:
\begin{itemize}
\item \textbf{Thermal saddle matches bulk.} On the $\phi' = 0$ and $\tau' = \frac{2\pi}{\beta}$ saddle,~\eqref{eq:DefoL} reduces to
\bne -\beta L_E = \frac{\eta}{4\lambda} (\beta_h - \beta). \label{eq:sadLE} \ene
This exactly matches the on-shell gravitational action~\eqref{eq:Zonsh}. 
On this saddle, the conserved momentum conjugate to $\tau$ equals $p_\tau = |\Phi_h|$.

\item \textbf{Seed limit.} In the $\lambda \to 0^-$ limit, on the AdS leg, the $1/\lambda$ term in~\eqref{eq:DefoL} becomes a narrow Gaussian enforcing $e^{\phi}= \tau'$. Making this substitution, one indeed recovers the seed trumpet Schwarzian~\eqref{eq:seedLE}:
\bne \begin{split} 
\lim_{\lambda \to 0^-} L_{E}|_{\eta = +1} 
&= \frac{C}{2}\left(\left( \frac{\tau''}{\tau'} \right)^2+ \tau'^2 \right), \qquad \text{on }e^{\phi}= \tau'.
\label{eq:seedL2} 
\end{split} \ene
\end{itemize}

To take the $\lambda \to \infty$ limit of the deformed Lagrangian~\eqref{eq:DefoL}, corresponding to shrinking the boundary to the AdS/dS interface, care must be taken, because the boundary clock degenerates ($\gamma_{\tau\tau} \to \infty$ as $\Phi_b \to 0$; see~\eqref{eq:dict}). To take this limit, it is best to redefine boundary time to, for example, the proper length along the boundary.

\paragraph{Routhian form.} 
We can express~\eqref{eq:DefoL} in an equivalent, simplified form by Legendre transforming with respect to $\tau$ only (giving a Routhian), and this will eliminate $\tau$ because $\tau$ is cyclic in~\eqref{eq:DefoL}. The result is
\bne \begin{split} \mathcal{R} = L_E - p_\tau \tau' = \frac{1}{4\lambda} \left( \eta - \sqrt{(1-4\lambda C \phi'^2)(\eta - 4\lambda C e^{2\phi} + 8\lambda p_\tau e^\phi )} \right). \label{eq:routh} \end{split} \ene
If we take the seed limit, $\lambda \to 0$ of~\eqref{eq:routh} on the $\eta = +1$ leg, we get
\bne \mathcal{R} = \frac{C}{2}(\phi'^2 + e^{2\phi})-p_\tau e^\phi + O(\lambda). \ene
This is a known Liouville-type formulation of Schwarzian quantum mechanics~\cite{Bagrets:2016cdf, Mertens:2017mtv}. 

\paragraph{Worldline gravity form.}
We can also interpret the deformed Lagrangian in~\eqref{eq:defoLL} as the seed Schwarzian theory coupled to one-dimensional gravity, which is the one-dimensional analogue of how $\TTbar$-deforming a two-dimensional CFT is equivalent to coupling it to JT gravity~\cite{Dubovsky:2017cnj, Dubovsky:2018bmo}. To see this interpretation, use the constraint in~\eqref{eq:defoLL} to eliminate $\phi$ and get, up to total derivatives,
\bne L_E = -\frac{C}{\sigma} \left( \Sch\left(\tanh\frac{\tau}{2},u\right) - \frac{1}{2} \frac{ \sigma'^2}{\sigma^2} \right) - \tilde{f}(\sigma). \label{eq:einbeinL} \ene
We can write this in a simpler form if we use the bulk Killing time $s$ for boundary time instead of $u$:
\bne I_E = \int ds \left( -C\Sch \left(\tanh  \frac{\tau}{2},s\right) - \frac{\tilde{f}(\sigma)}{\sigma} \right) , \qquad ds = \sigma du.\ene
This is the Lagrangian for a hyperbolic Schwarzian coupled to gravity with einbein potential $\tilde f$. In the seed limit $\lambda \to 0$, the potential~\eqref{eq:Gcent} localises the einbein to $\sigma \to 1$, and~\eqref{eq:einbeinL} reduces to the seed Schwarzian.

The easiest way to see that the deformed Lagrangian is the seed Schwarzian plus corrections is to take~\eqref{eq:einbeinL}, eliminate $\sigma$ by putting it on-shell and integrating it out using its equation of motion, and then expand the resulting Lagrangian in small $\lambda$. 

\section{Flow of the quantum centaur partition function} \label{sec:quantum_correspondence}

Recall from Sec.~\ref{sec:TTbar} that, given a deformed energy spectrum $E = f(E_0)$, the deformed partition function is an integral transform of the seed partition function $Z_0$.	The map from the seed to the deformed partition function is exact, because it only uses that $H = f(H_0)$. 
For the centaur model, the deformed spectrum is~\eqref{eq:ESol}, for which the kernel is%
\footnote{Relevant identity:
\bne \int_0^\infty d\beta \beta^{-\nu-1}e^{-a\beta -b \beta^{-1}} = 2 \left ( \frac{a}{b} \right)^{\nu/2} K_\nu (2 \sqrt{ab}), \qquad \text{if }a,b >0.\ene
}
\bne \cK(\beta,\beta') = \frac{\beta}{\sqrt{-8\pi \lambda}} \frac{1}{\beta'^{3/2}} \exp \left( \frac{\beta^2 - 2\eta\beta \beta' + \eta \beta'^2}{8\beta'\lambda} \right ). \label{eq:CentK} \ene

\subsection{Seed centaur quantum partition function}

In AdS JT gravity, the exact trumpet partition function is~\cite{Saad:2019lba}
\bne Z_{\rm{trumpet}}(\beta,b) = \sqrt{\frac{C}{2\pi\beta}} \exp \left( - \frac{Cb^2}{2\beta} \right). \label{eq:Ztrump}\ene
The $\Phi>0$ component of the centaur geometry is identical to the AdS trumpet with geodesic boundary length $b = 2\pi$.
So, if we neglected interface fluctuations, the seed centaur partition function would be $e^{S_0} Z_{\text{trumpet}}(\beta,2\pi)$. This is correct at the classical level, i.e. the exponent of~\eqref{eq:Ztrump} is correct, because neither the interface nor the cap contributes to the on-shell bulk action. The one-loop prefactor is not correct, however, because the interface fluctuates. The trumpet and the centaur geometries both have one rotational zero mode from their $U(1)$ isometry. We will show that the centaur model has an additional two zero modes in its interface action corresponding to tilts of the spherical cap.

The correct seed centaur partition function is%
\footnote{Note that~\eqref{eq:seedZ3} equals the analytic continuation $C \to e^{i\pi} C$ of the AdS JT disk partition function. We do not have a physical explanation for why this is the case, but it may be related to the $C<0$ ``anti-Schwarzian" theory discussed in~\cite{Blommaert:talk2026}.
}
\bne \boxed{Z_0^{\text{centaur}} (\beta)  = -\frac{i}{\sqrt{2\pi}} \left(\frac{C}{\beta}\right)^{3/2} 
\exp \left(S_0 - 2\pi^2 C /\beta \right).} \label{eq:seedZ3} \ene
We will derive this in three complementary ways, each of which highlights a different aspect of the physics.

\subsubsection{Glueing caps on trumpets} The first and easiest way to derive the seed partition function is by glueing the trumpet partition function to the spherical cap's wavefunction: 
\bne Z_{0}^{\text{centaur}} (\beta) = \int_0^\infty db Z_{\rm{trumpet}} (\beta,b) \psi_{\text{cap}} (b). \label{eq:gluing} \ene
$\psi_{\text{cap}} (b)$ can be derived from the JT gravity limit of the known cap wavefunction in sine dilaton gravity~\cite{Griguolo:2025kpi, Blommaert:2025rgw}, which is 
\bne \psi_{\text{cap}} (b) = 
\frac{e^{S_0}}{2\pi i} \delta'(b-2\pi) .
\label{eq:dScap}
\ene
Plugging this into~\eqref{eq:gluing} gives
\bne Z_0^{\text{centaur}} (\beta) = -\frac{e^{S_0}}{2\pi i} \del_b Z_{\rm{trumpet}}(\beta,b)\big|_{b=2\pi} , \label{eq:seedZ2} \ene
which matches~\eqref{eq:seedZ3}.
This way of calculating the seed centaur partition function is similar to how one can calculate the AdS JT disk partition function by glueing a negative curvature cap onto the trumpet~\cite{Griguolo:2025kpi}:
\bne Z_{\text{disk}}(\beta) = \int db Z_{\text{trumpet}}(\beta,b) \psi_{\text{AdS-cap}} (b) .\label{eq:diskgl}\ene
The authors of~\cite{Griguolo:2025kpi} use $\psi_{\text{AdS-cap}} \sim \delta'(b-2\pi i)$; the hyperbolic disk geometry is the trumpet metric with imaginary geodesic boundary length $b = 2\pi i$.
\subsubsection{Fluctuation mode counting} The prefactor of the seed centaur partition function~\eqref{eq:seedZ3} and the trumpet's differ by two powers of $\sqrt{C/\beta}$. 
In the Schwarzian path integral, each zero mode of the action is gauged and contributes a $\sqrt{C/\beta}$ factor to the one-loop prefactor of the partition function~\cite{Stanford:2017thb}.
This indicates that the $(C/\beta)^{3/2}$ in~\eqref{eq:seedZ3} comes from three zero modes which we have to identify. One of these zero modes comes from the $U(1)$ isometry, which the centaur shares with the trumpet, and 
we will show that the fluctuations of the $\Phi = 0$ interface contribute an additional two ``tilt" zero modes of the centaur's cap.

First we need to expand the action~\eqref{eq:gdact} to quadratic order in fluctuations about the classical saddle.
Let $\Phi_{\text{cl}}$ be the classical dilaton profile for the centaur saddle, and $\Gamma$ the classical interface at $\Phi_{\text{cl}}|_{\Gamma} = 0$. The centaur potential expanded to quadratic order in dilaton fluctuations is
\bne -U(\Phi) = |\Phi_{\text{cl}}+ \delta \Phi| = |\Phi_{\text{cl}}| + \sgn(\Phi_{\text{cl}}) \delta \Phi + \delta (\Phi_{\text{cl}}) \delta \Phi^2 + O(\delta \Phi^3). \label{eq:potex}\ene  
Let us use this to expand the bulk piece of the action~\eqref{eq:gdact} to first and second order in $\delta \Phi$:
\bne I^{(1)}_{E,{\text{bulk}}} + I^{(2)}_{E,{\text{bulk}}} = -\frac{1}{2}\int_{M} d^2 x \sqrt{g} (R+2\sgn(\Phi_{\text{cl}}))\delta \Phi + \int_\Gamma ds\left(\delta \Phi \Delta k_g - \frac{\delta\Phi^2}{|\nabla \Phi_{\text{cl}}|}\right), \label{eq:gammI} \ene  
where $\Delta k_g$ is the discontinuity in the geodesic curvature across $\Gamma$ (this term can be derived using Gauss-Bonnet). If we take~\eqref{eq:gammI} and integrate out $\delta \Phi$ along the imaginary axis, then it enforces $R = -2 \sgn(\Phi_{\text{cl}})$ and, using that $|\nabla \Phi_{\text{cl}}| = 2\pi C/\beta$ on $\Gamma$, reduces~\eqref{eq:gammI} to a quadratic action localised on the interface: 
\bne I_{\text{int.}}^{(2)} = \frac{\pi C}{2\beta} \int_{\Gamma} ds (\Delta k_g)^2. \label{eq:Iint} \ene
This is the interface quadratic action.

Recall that the classical $\Gamma$ is a geodesic of proper length $2\pi$ joining half a hyperbolic cylinder to half a sphere. Take it to be the $\rho = 0$ curve in the hyperbolic cylinder $ds^2 = d\rho^2 + \left(\frac{b}{2\pi}\right)^2 \cosh^2 \rho \,d\varphi^2$, and the $\theta = \pi/2$ equator on the sphere $ds^2 = d\theta^2 + \sin^2 \theta d\varphi^2$, both with angular periodicity $\varphi \sim \varphi + 2\pi$. 
Now we are going to let the interface curve fluctuate. This fluctuating curve joins $\rho \geq f(\varphi)$ of the hyperbolic cylinder with $\theta \leq \pi/2 + g(\varphi)$ of the sphere. 
To write~\eqref{eq:Iint} in terms of fluctuation modes, we will need that the geodesic curvature discontinuity across this wobbly interface is
\bne \Delta k_g\big|_{\Gamma} = ( \del_{\varphi}^2 f  - f) - (\del_{\varphi}^2 g + g) = \sum_{n \in \mathds{Z}} \left( -(n^2 + 1) f_n + (n^2-1) g_n\right) e^{in \varphi} \label{eq:DeltaK} \ene
We also need to match the proper length of the interface curve on the cylinder and the sphere, and this relates the cylinder's waist length to the interface fluctuation modes as follows (dropping terms higher than quadratic order):
\bne b - 2\pi =  \pi \sum_{n \in \mathds{Z}} (  (n^2 -1) |g_n|^2 - (n^2 +1)|f_n|^2 ). \label{eq:constr} \ene
Eq.~\eqref{eq:constr} shows that $b = 2\pi$ for the classical interface curve with $f_n = g_n = 0$, but that for generic interface fluctuations, $b$ is not $2\pi$. 
Since the boundary action depends on $b$, these fluctuations contribute another term to the quadratic effective action, which is derived by expanding the trumpet partition function around $b = 2\pi$:
\bne Z_{\text{trumpet}} \propto \exp\left( -\frac{Cb^2}{2\beta} \right) = \exp\bigg( -\frac{2\pi^2 C}{\beta} - \underbrace{\frac{2\pi C}{\beta}(b-2\pi)}_{I^{(2)}_{\text{trumpet}}} + \dots \bigg) \ene
All in all, the total quadratic effective action is
\bne I^{(2)}_E = I^{(2)}_{\text{int.}} + I^{(2)}_{\text{trumpet}} = \frac{\pi^2 C}{\beta} \sum_{n \in \mathds{Z}} (n^4-1) |u_n|^2,\qquad u_n := g_n -f_n \label{eq:interfaceI} \ene 
For the second equality, we used both~\eqref{eq:DeltaK} and~\eqref{eq:constr}.
Eq.~\eqref{eq:interfaceI} shows that the $u_{0}$ breathing mode in~\eqref{eq:interfaceI} is a negative mode, which is why~\eqref{eq:seedZ3} is imaginary. It also shows that $u_{\pm 1}$ are zero modes of the quadratic action $I_E^{(2)}$.
They account for the two additional powers of $\sqrt{C/\beta}$ in the centaur model's one-loop prefactor. 
These $u_{\pm 1}$ modes correspond to tilt modes, moving the hemisphere cap on the $S^2$ without deforming it.

Our fluctuation mode analysis explains the $i (C/\beta)^{3/2}$ component of the one-loop prefactor in~\eqref{eq:seedZ3}. It does not fix the numerical component of the prefactor nor establish one-loop exactness.

\subsubsection{Extrapolation of defect gas formula} 
JT gravity with a gas of conical defects has a dilaton potential of the form
\bne U(\Phi) = -\Phi - \int_0^1 d\theta \,\zeta(\theta) e^{-2\pi(1-\theta)\Phi}, \label{eq:TUWpot}\ene
where $\zeta$ is the fugacity of defects with deficit angle $2\pi(1-\theta)$. This theory has a known matrix integral dual~\cite{Turiaci:2020fjj, Maxfield:2020ale, Witten:2020wvy}. This is relevant to our calculation of the centaur model's seed partition function because the exact density of states for potentials of the form~\eqref{eq:TUWpot} is known. 
However, our centaur potential $U = -|\Phi|$ does not fit into this class of potentials because, for any $\zeta\neq0$, the defect gas potential $U$ in~\eqref{eq:TUWpot} grows exponentially, not linearly, as $\Phi \to -\infty$. Let us press ahead regardless and apply the formula for the density of states from~\cite{Turiaci:2020fjj} to the centaur potential. We find
\footnote{
The general formula for the density of states for the potentials of the form~\eqref{eq:TUWpot} is the following inverse Laplace transform~\cite{Turiaci:2020fjj}
\bne \rho(E) = \frac{C e^{S_0}}{\pi} \int \frac{dy}{2\pi i} e^{2\pi y} \tanh^{-1} \left( \sqrt{\frac{E-\tilde{E}}{-\frac{1}{C}\int_0^y U(\Phi) d\Phi-\tilde{E}}}\right) \label{eq:DoSeq}\ene
where $\tilde{E}$ is the spectral edge. For the centaur model, $-\int_0^y U(\Phi) d\Phi = \frac{1}{2} y|y|$ and $\tilde{E} = -\infty$ (the limit $\tilde{E} \to-\infty$ is taken after evaluating~\eqref{eq:DoSeq}). 
}
\bne \begin{split} 
	\rho_0 (E) 
	&= \frac{C}{4\pi^2} e^{S_0 + 2\pi \sgn(E)\sqrt{2C|E|}}
\end{split} \label{eq:cenDoS}\ene
Let us split~\eqref{eq:cenDoS} into its positive and negative energy components:
\bne \rho_0 (E) =  \underbrace{\frac{C}{4\pi^2} e^{S_0 - 2\pi\sqrt{2C|E|}}}_{\rho_0^{\text{centaur}}(E)} \Theta(-E) + \bigg(\underbrace{\frac{C}{2\pi^2} e^{S_0} \sinh(2\pi \sqrt{2CE}) }_{\rho^{\text{disk}}_0(E)} + \underbrace{\frac{C}{4\pi^2} e^{S_0 - 2\pi \sqrt{2CE}}}_{\delta\rho_0(E)}\bigg)\Theta(E) \label{eq:cenDoS2} \ene
We have identified the negative energy states with the centaur sector because the centaur geometries have negative energy. The microcanonical entropy of this sector is $ \log \rho_0^{\text{centaur}} (E) = S_0 + 2\pi \Phi_h (E)+ \log(C/4\pi^2)$, i.e. the dS horizon entropy. The positive energy sector contains both the disk states, $\rho_0^{\text{disk}}$, plus a correction $\delta \rho_0$, which plausibly reflects large dilaton fluctuations about the disk saddle to $\Phi <0$, where the potentials of the centaur model and AdS JT differ. The correction is exponentially suppressed at high energies: $\delta \rho_0/\rho^{\text{disk}}_0 \sim e^{-4\pi\sqrt{2CE}}$ as $E\to \infty$.

Now we calculate the partition function from~\eqref{eq:cenDoS2}. Let us separate it into positive and negative energy contributions:
\bne Z_0(\beta) = \underbrace{\int_{-\infty}^0 dE \rho^{\text{centaur}}_0 e^{-\beta E}}_{Z_{0,-}(\beta)} + \underbrace{\int_{0}^\infty dE (\rho^{\text{disk}}_0+ \delta \rho_0) e^{-\beta E}}_{Z_{0,+}(\beta)}. \label{eq:Z0lap}\ene
$Z_{0,+}$ is a convergent integral, but $Z_{0,-}(\beta)$ diverges for any $\beta>0$, so we define it by analytic continuation from negative to positive $\beta$.
Doing so and then taking the imaginary part of the resulting $Z_0$, the centaur seed partition function appears:
\bne \Im \left( Z_0(\beta) \right) = \pm \frac{1}{2} \left|Z_0^{\text{centaur}}(\beta)\right|, \label{eq:imagZ} \ene
where $Z_0^{\text{centaur}}$ is~\eqref{eq:seedZ2}. The $\pm$ sign comes from the choice of whether to analytically continue clockwise or anti-clockwise around the $\beta =0$ branch point.
Both the factor of $1/2$ in~\eqref{eq:imagZ} and the fact that the centaur states appear in the imaginary part of $Z$ are characteristic features expected of subdominant Euclidean saddles with negative modes (like the centaur geometries), as originally studied in the gravitational context in~\cite{Gross:1982cv,Ginsparg:1982rs}. 
The negative energy centaur saddle point in the integral~\eqref{eq:Z0lap} locally minimises the integrand on the real $E$ axis (recall the negative heat capacity we saw in~\eqref{eq:Capac}), so the steepest descent contour through this saddle is in the imaginary $E$ direction, which is why the centaur contributes to the imaginary part of $Z_0$. 

The real part of $Z_0(\beta)$ contains both $Z_0^{\text{disk}}(\beta)$ and an additional real piece not associated with any saddle, with contributions from both $Z_{0,-}$ and $\delta \rho_0$.

In summary, the defect gas approach gives the same centaur seed partition function as our other derivations, including the one-loop prefactor. This is despite the centaur potential not belonging to the class of potentials in~\eqref{eq:TUWpot}, which could be evidence that the defect gas formulas have a wider regime of validity than is apparent.

\subsection{Deformed quantum partition function}
Applying the kernel~\eqref{eq:CentK} to the seed partition function~\eqref{eq:seedZ2} gives the following deformed partition function
\bne \begin{split} Z^{\text{centaur}}_\lambda(\beta) &= - \frac{i \eta \beta C^{3/2} e^{S_0-\frac{\eta\beta}{4\lambda}} }{2\pi\sqrt{- \lambda}(\beta^2 -16 \pi^2 \lambda C)}  K_2 \left (\frac{1}{4} \sqrt{\frac{\eta(\beta^2 - 16 \pi^2 \lambda C)}{\lambda^2}}  \right) \\
&=-\frac{ i \beta C^{3/2} e^{S_0-\frac{\eta\beta}{4\lambda}} }{2\pi \sqrt{- \lambda}\beta_h^2}  K_2 \left (-\frac{\eta \beta_h}{4\lambda}  \right)
. \label{eq:defZ} \end{split} \ene
The integral against the kernel requires $\eta/\lambda <0$ to be convergent. Then, since the holographic sign for $\lambda$ is positive, on the AdS leg ($\eta = +1$) we define the deformed partition function by analytic continuation of~\eqref{eq:defZ} from negative to positive $\lambda$. We use that the analytic continuation of $K_2$ is 
\bne K_2(x e^{\pm i\pi}) = K_2(x) \mp i\pi I_2 (x). \ene
Thus, 
\bne 
\boxed{
Z_\lambda^{\text{centaur}} (\beta) = \frac{ \beta C^{3/2} e^{S_0} }{2\pi \sqrt{ \lambda}\beta_h^2} 
\begin{cases}
	e^{-\frac{\beta}{4\lambda}} \left(- i\pi I_{2} \left (\frac{\beta_h}{4\lambda} \right) \pm K_{2} \left (\frac{\beta_h}{4\lambda} \right ) \right)  \qquad &\text{AdS leg} \\
	e^{\frac{\beta}{4\lambda}}K_{2} \left (\frac{\beta_h}{4\lambda} \right) \qquad &\text{dS leg}
\end{cases}
}
\label{eq:Ztwolegs}
\ene
The partition function~\eqref{eq:Ztwolegs} becomes real on the dS leg. 
This reflects the fact that the centaur saddle is thermodynamically stable on the dS leg (recall the sign flip in the heat capacity~\eqref{eq:Capac}).

As a consistency check of~\eqref{eq:Ztwolegs}, we should recover the seed partition function in the $\lambda \to 0$ limit on the AdS leg. In this limit, the imaginary part of $Z_\lambda^{\text{centaur}} (\beta)$ dominates and correctly asymptotes to~\eqref{eq:seedZ3}. The real part   becomes non-perturbatively small:
\bne e^{-\frac{\beta}{4\lambda}}K_{2} \left (\frac{\beta_h}{4\lambda} \right ) \sim \sqrt{\frac{2\pi \lambda}{\beta}} e^{-\frac{\beta}{2\lambda}+ \frac{2\pi^2 C}{\beta}} \qquad \text{as } \lambda \to 0^+. \label{eq:BessL}\ene
The $\pm$ term in~\eqref{eq:Ztwolegs} is a non-perturbative ambiguity of the $\TTbar$ flow (for discussion of such ambiguities in JT gravity, see~\cite{Griguolo:2021wgy}).
As a further consistency check, the exponent of~\eqref{eq:defZ} on the AdS leg matches the on-shell result~\eqref{eq:onshZ} in the classical limit ($C\to\infty$ while holding $\beta$ and $\lambda C$ fixed).

\subsubsection{Quantum de Sitter entropy}
Let us calculate the canonical entropy $S = (1-\beta \del_\beta) \log Z$ of~\eqref{eq:Ztwolegs} on the dS leg. The semiclassical large-$C$ loop expansion is
\bne S = \underbrace{S_0 + 2\pi \Phi_h}_{S_{\rm{classical}}} +\underbrace{ \log \frac{\beta}{\beta_h} - \frac{3}{2}\log{\frac{\beta_h}{C}} - \frac{5}{2} \frac{\beta^2}{\beta_h^2} -1 -\log(\sqrt{2\pi}) }_{S_\text{1-loop}} +  O\left(1/C \right) \label{eq:quantS}\ene
$S_{\rm{classical}}$ is the standard Gibbons-Hawking horizon entropy. 
The classical entropy is $\lambda$-invariant because it is the area of the horizon, which is unaffected by the cutoff radius.
The classical entropy decreases as $\Phi_h$ becomes more negative.
The origin of each term in $S_{\text{1-loop}}$ are as follows:
\begin{itemize}
\item The $-\frac{3}{2} \log \frac{\beta_h}{C}$ term is the standard Schwarzian zero mode contribution.
\item The $\log \frac{\beta}{\beta_h} = - \log\frac{ dE}{dE_0}$ term is a Jacobian/redshift factor coming from how the density of states changes as the boundary clock changes under the flow:
\bne \rho(E) dE = \rho_0 (E_0) dE_0. \label{eq:redshift} \ene
\item The $\frac{\beta^2}{\beta_h^2}$ term is the first law contribution from the one-loop correction to the thermal energy:
\bne \beta E_{\text{1-loop}} := -\beta \del_\beta \log Z_{\text{1-loop}} = -\frac{5}{2} \frac{\beta^2}{\beta_h^2} - 1 \label{eq:E1loop} \ene

\end{itemize}

In the stretched horizon limit, $\Phi_b \to \Phi_h$, the Jacobian factor $\log$ term in~\eqref{eq:quantS} diverges.

\subsection{Match with Hartle-Hawking wavefunction}

If we express the dS leg of~\eqref{eq:Ztwolegs} in terms of bulk variables, we get
\bne Z_\lambda^{\text{centaur}} = \frac{1}{\pi} \frac{L\Phi_b^2}{4\pi^2 - L^2} e^{S_0-\Phi_b L} K_2\left(|\Phi_b|\sqrt{4\pi^2 - L^2} \right) \label{eq:deZb} \ene

Eq.~\eqref{eq:deZb} \textit{exactly} matches an independent bulk calculation in finite-cutoff dS JT gravity. For fixed boundary length $L$ and dilaton $\Phi_b$, the expanding branch of the Hartle-Hawking wavefunction for dS JT gravity is~\cite{Iliesiu:2020zld}
\bne \Psi_+ = \frac{L \Phi_b^2}{L^2 - 4\pi^2 - i\epsilon} K_2 \left (i  \sqrt{\Phi_b^2 (L^2 - 4\pi^2 - i\epsilon )} \right). \label{eq:IKTV_HH} \ene
Comparing to~\eqref{eq:deZb}, we find a match,
\bne \boxed{Z^{\text{centaur}}_\lambda = -\frac{1}{\pi} e^{S_0 - \Phi_b L} \Psi_+ } \qquad \text{for } \eta = -1, L < 2\pi. \label{eq:Zpsim}\ene
Their prefactors differ by $e^{S_0 - \Phi_b L}$, which comes from our including counterterm and topological terms in the action~\eqref{eq:gdact}, and a $-1/\pi$ numerical normalisation. 

Eq.~\eqref{eq:IKTV_HH} is a solution of the radial Wheeler-de Witt equation to all orders in perturbation theory~\cite{Iliesiu:2020zld, Henneaux:1985nw}. Since the $\TTbar$ flow equation is exact, that our deformed partition function matches $\Psi_+$ is evidence that the seed partition function is one-loop exact. 
It is not clear from the gravitational path integral why that should be.%
\footnote{For AdS JT gravity, the dilaton potential $U = - \Phi$ is linear, so the dilaton acts as a Lagrange multiplier in the gravitational path integral. It enforces $R = -2$, so the only remaining degree of freedom is the shape of the boundary curve, whose dynamics in the infinite cutoff limit are Schwarzian with a one-loop exact partition function~\cite{Stanford:2017thb}. 
In contrast, the centaur potential is only \textit{piecewise}-linear in $\Phi$, so the dilaton does not act as a Lagrange multiplier; indeed, we saw non-trivial interface dynamics in our fluctuation mode analysis.} 
A direct argument, such as a demonstration that the non-Gaussian interface modes do not contribute to $Z_0^{\text{centaur}}$, would be interesting.

Gravitationally, we expect a match like~\eqref{eq:Zpsim} because both sides are calculated by the same single-boundary path integral, but we calculated $Z^{\text{centaur}}_\lambda$ from the boundary side, so this is non-trivial evidence that the $\TTbar$-deformed theory is the correct boundary dual to all perturbative orders.

The match~\eqref{eq:Zpsim} only holds for $\Phi_b <0$, as expected. When $\Phi_b <0$, the dilaton is negative inside the cutoff boundary, and the potentials of dS JT and the centaur model coincide. The theories differ for $\Phi_b > 0$; they have different saddles. When $L > 2\pi$, the centaur model has the AdS disk and the centaur, whereas dS JT gravity's saddle is complex: the $S^2$ hemisphere glued to an expanding Lorentzian dS$_2$.

The Hartle-Hawking wavefunction $\Psi_+$ has a double pole in $L$ when $\Phi_b = 0$:
\bne \lim_{\Phi_{b} \to 0} \Psi_+ =  -\frac{2 L}{(L^2 - 4\pi^2-i\epsilon)^2} .\ene
By the Sokhotski–Plemelj theorem, the $\delta$-function piece of this is proportional to $\delta'(L-2\pi)$. This is another way of deriving the dS cap wavefunction~\eqref{eq:dScap}, up to normalisation, but we did not use it, because then the match~\eqref{eq:Zpsim} would be a circular argument.

If we had used the naive seed partition function $Z_0^{\text{centaur}} = Z_{\text{trumpet}}(\beta,2\pi)$, we would have gotten $K_1$ instead of $K_2$ in the deformed partition function; having the correct one-loop prefactor in the seed centaur partition function is important for the match with~\eqref{eq:IKTV_HH}.

\section{Future work}\label{sec:future_work}
Our model may be a useful tool for the following active open problems:
\begin{itemize}
\item \textbf{The phase of the dS partition function}~\cite{Polchinski:1988ua,Maldacena:2024spf,Chen:2025jqm,Shi:2025amq,Ivo:2025yek}\textbf{.} The seed centaur partition function~\eqref{eq:seedZ3} is purely imaginary, because of the negative mode of the AdS/dS interface. The deformed partition function becomes purely real on the dS leg. Can the cutoff surface be understood as an observer that removes the imaginary phase~\cite{Maldacena:2024spf}?
\item \textbf{Worldline correlators and anti-scrambling.} Calculating boundary correlators would test the dual against bulk worldline Green functions, and possibly shed light on the recent ``anti-scrambling" puzzles~\cite{Cui:2026bcd, Kim:2026jvp, Chen:2026boh, Harlow:2026pwe}.
\item \textbf{Higher topologies and matrix models}~\cite{Saad:2019lba}\textbf{.} We restricted ourselves to disk topology. Higher topologies would contribute non-perturbative corrections. The interplay between $\TTbar$ and matrix models~\cite{Rosso:2020wir} is worth exploring in our dS context~\cite{Cotler:2024xzz}.
\item \textbf{A microscopic dS dual.} Our boundary theories are disk-level and have continuous spectra. They should be understood as an averaged or coarse-grained effective description of a microscopic theory, like the relation between SYK and JT gravity. However, if we had a microscopic dual of the seed centaur model (possibly SYK-like?~\cite{Anninos:2022qgy, Blommaert:2024ymv}), we would have a microscopic dual of dS$_2$ gravity through $H = f(H_0)$.
\end{itemize}

\acknowledgments

I am grateful to Dio Anninos, Daniel Jafferis, Douglas Stanford, and Zhenbin Yang for useful discussions. I also thank Andy Svesko and Manus Visser for initial collaboration, and Carly KleinStern for proof-reading. My work is supported by FWO-Vlaanderen projects G012222N and G0A2226N, the VUB Research Council through the Strategic Research Program High-Energy Physics, and FWO-Vlaanderen through Senior Postdoctoral Fellowship 1223125N.

\paragraph{Disclaimers.} 
This paper contains no AI-generated content. No centaurs were hurt in the making of this paper. 

\bibliography{biblio4}

@article{Aalsma:2020aib,
  title = {Chaos and Complementarity in de {{Sitter}} Space},
  author = {Aalsma, Lars and Shiu, Gary},
  year = 2020,
  month = may,
  journal = {Journal of High Energy Physics},
  volume = {05},
  number = {5},
  eprint = {2002.01326},
  primaryclass = {hep-th},
  pages = {152},
  issn = {1029-8479},
  doi = {10.1007/JHEP05(2020)152},
  urldate = {2026-12-21},
  archiveprefix = {arXiv}
}

@article{Aguilar-Gutierrez:2024nst,
  title = {{{$T\overline{T}$}} Deformations from {{AdS}}{$_2$} to {{dS}}{$_{2}$}},
  author = {{Aguilar-Gutierrez}, Sergio E. and Svesko, Andrew and Visser, Manus R.},
  year = 2025,
  month = jan,
  journal = {JHEP},
  volume = {01},
  eprint = {2410.18257},
  primaryclass = {hep-th},
  pages = {120},
  publisher = {arXiv},
  doi = {10.1007/JHEP01(2025)120},
  urldate = {2024-12-02},
  archiveprefix = {arXiv}
}

@inproceedings{Alishahiha:2004md,
  title = {The {{dS}}/{{dS}} Correspondence},
  booktitle = {{{AIP Conf}}. {{Proc}}.},
  author = {Alishahiha, Mohsen and Karch, Andreas and Silverstein, Eva and Tong, David},
  year = 2004,
  month = dec,
  volume = {743},
  eprint = {hep-th/0407125},
  pages = {393--409},
  issn = {0094243X},
  doi = {10.1063/1.1848341},
  urldate = {2026-07-07},
  archiveprefix = {arXiv}
}

@article{Anninos:2011af,
  title = {Static {{Patch Solipsism}}: {{Conformal Symmetry}} of the de {{Sitter Worldline}}},
  shorttitle = {Static {{Patch Solipsism}}},
  author = {Anninos, Dionysios and Hartnoll, Sean A. and Hofman, Diego M.},
  year = 2012,
  journal = {Classical and Quantum Gravity},
  volume = {29},
  number = {7},
  eprint = {1109.4942},
  primaryclass = {hep-th},
  pages = {075002},
  issn = {0264-9381, 1361-6382},
  doi = {10.1088/0264-9381/29/7/075002},
  urldate = {2026-07-03},
  archiveprefix = {arXiv}
}

@article{Anninos:2011ui,
  title = {Higher {{Spin Realization}} of the {{dS}}/{{CFT Correspondence}}},
  author = {Anninos, Dionysios and Hartman, Thomas and Strominger, Andrew},
  year = 2016,
  month = dec,
  journal = {Class. Quant. Grav.},
  volume = {34},
  number = {1},
  eprint = {1108.5735},
  primaryclass = {hep-th},
  pages = {015009},
  publisher = {arXiv},
  doi = {10.1088/1361-6382/34/1/015009},
  urldate = {2026-12-21},
  archiveprefix = {arXiv}
}

@article{Anninos:2012qw,
  title = {De {{Sitter Musings}}},
  author = {Anninos, Dionysios},
  year = 2012,
  journal = {International Journal of Modern Physics A},
  volume = {27},
  number = {13},
  eprint = {1205.3855},
  primaryclass = {hep-th},
  pages = {1230013},
  issn = {0217-751X, 1793-656X},
  doi = {10.1142/S0217751X1230013X},
  urldate = {2026-06-19},
  archiveprefix = {arXiv}
}

@article{Anninos:2017hhn,
  title = {Infrared Realization of {{dS}}{$_2$} in {{AdS}}{$_{2}$}},
  author = {Anninos, Dionysios and Hofman, Diego M.},
  year = 2018,
  month = mar,
  journal = {Class. Quant. Grav.},
  volume = {35},
  number = {8},
  eprint = {1703.04622},
  primaryclass = {hep-th},
  pages = {085003},
  publisher = {arXiv},
  doi = {10.1088/1361-6382/aab143},
  urldate = {2024-12-02},
  archiveprefix = {arXiv}
}

@article{Anninos:2018svg,
  title = {De {{Sitter}} Horizons \& Holographic Liquids},
  author = {Anninos, Dionysios and Galante, Dami{\'a}n A. and Hofman, Diego M.},
  year = 2019,
  month = jul,
  journal = {JHEP},
  volume = {07},
  eprint = {1811.08153},
  primaryclass = {hep-th},
  pages = {038},
  publisher = {arXiv},
  doi = {10.1007/JHEP07(2019)038},
  urldate = {2024-12-02},
  archiveprefix = {arXiv}
}

@article{Anninos:2020cwo,
  title = {Constructing {{AdS}}{$_2$} Flow Geometries},
  author = {Anninos, Dionysios and Galante, Dami{\'a}n A.},
  year = 2021,
  month = feb,
  journal = {Journal of High Energy Physics},
  volume = {02},
  number = {2},
  eprint = {2011.01944},
  primaryclass = {hep-th},
  pages = {045},
  issn = {1029-8479},
  doi = {10.1007/JHEP02(2021)045},
  urldate = {2026-12-20},
  archiveprefix = {arXiv}
}

@article{Anninos:2022hqo,
  title = {Interpolating Geometries and the Stretched {{dS}}{$_2$} Horizon},
  author = {Anninos, Dionysios and Harris, Eleanor},
  year = 2022,
  month = nov,
  journal = {JHEP},
  volume = {11},
  eprint = {2209.06144},
  primaryclass = {hep-th},
  pages = {166},
  publisher = {arXiv},
  doi = {10.1007/JHEP11(2022)166},
  urldate = {2024-12-02},
  archiveprefix = {arXiv}
}

@article{Anninos:2022qgy,
  title = {Renormalisation Group Flows of Deformed {{SYK}} Models},
  author = {Anninos, Dionysios and Galante, Dami{\'a}n A. and Sheorey, Sameer U.},
  year = 2023,
  month = nov,
  journal = {JHEP},
  volume = {11},
  eprint = {2212.04944},
  primaryclass = {hep-th},
  pages = {197},
  publisher = {arXiv},
  doi = {10.1007/JHEP11(2023)197},
  urldate = {2026-12-14},
  archiveprefix = {arXiv}
}

@article{Anninos:2022ujl,
  title = {Finite Features of Quantum de {{Sitter}} Space},
  author = {Anninos, Dionysios and Galante, Dami{\'a}n A. and M{\"u}hlmann, Beatrix},
  year = 2022,
  month = dec,
  journal = {Classical and Quantum Gravity},
  volume = {40},
  number = {2},
  eprint = {2206.14146},
  primaryclass = {hep-th},
  pages = {025009},
  issn = {0264-9381, 1361-6382},
  doi = {10.1088/1361-6382/acaba5},
  urldate = {2026-11-06},
  archiveprefix = {arXiv}
}

@article{Araujo-Regado:2025elv,
  title = {Holographic Cosmology at Finite Time},
  author = {{Araujo-Regado}, Goncalo and Thavanesan, Ayngaran and Wall, Aron C.},
  year = 2026,
  month = apr,
  journal = {JHEP},
  volume = {04},
  eprint = {2511.04511},
  primaryclass = {hep-th},
  pages = {121},
  publisher = {arXiv},
  doi = {10.1007/JHEP04(2026)121},
  urldate = {2026-05-20},
  archiveprefix = {arXiv},
  copyright = {Creative Commons Attribution 4.0 International}
}

@article{Bagrets:2016cdf,
  title = {Sachdev--{{Ye}}--{{Kitaev}} Model as {{Liouville}} Quantum Mechanics},
  author = {Bagrets, Dmitry and Altland, Alexander and Kamenev, Alex},
  year = 2016,
  month = oct,
  journal = {Nuclear Physics B},
  volume = {911},
  eprint = {1607.00694},
  primaryclass = {cond-mat.str-el},
  pages = {191--205},
  issn = {05503213},
  doi = {10.1016/j.nuclphysb.2016.08.002},
  urldate = {2026-12-20},
  archiveprefix = {arXiv}
}

@article{Banihashemi:2022jys,
  title = {Thermodynamic Ensembles with Cosmological Horizons},
  author = {Banihashemi, Batoul and Jacobson, Ted},
  year = 2022,
  month = jul,
  journal = {Journal of High Energy Physics},
  volume = {07},
  number = {7},
  eprint = {2204.05324},
  primaryclass = {hep-th},
  pages = {042},
  issn = {1029-8479},
  doi = {10.1007/JHEP07(2022)042},
  urldate = {2026-12-17},
  archiveprefix = {arXiv}
}

@article{Batra:2024kjl,
  title = {Bulk-Local {{dS}}{$_3$} Holography: The Matter with {{$T\overline{T}$}} + {{$\Lambda$}}{$_{2}$}},
  shorttitle = {Bulk-Local {{dS}}\$\_3\$ Holography},
  author = {Batra, Gauri and De Luca, G. Bruno and Silverstein, Eva and Torroba, Gonzalo and Yang, Sungyeon},
  year = 2024,
  month = oct,
  journal = {JHEP},
  volume = {10},
  eprint = {2403.01040},
  primaryclass = {hep-th},
  pages = {072},
  publisher = {arXiv},
  doi = {10.1007/JHEP10(2024)072},
  urldate = {2026-07-07},
  archiveprefix = {arXiv}
}

@misc{Begines:2026dqu,
  title = {{{AdS}} to {{dS Flows Dual}} to {{Pseudo-Hermitian Theories}}},
  author = {Begines, Jos{\'e} M. and Faedo, Ant{\'o}n F. and Hoyos, Carlos and Musso, Daniele},
  year = 2026,
  month = nov,
  number = {arXiv:2611.08587},
  eprint = {2611.08587},
  primaryclass = {hep-th},
  publisher = {arXiv},
  doi = {10.48550/arXiv.2611.08587},
  urldate = {2026-12-20},
  archiveprefix = {arXiv}
}

@article{Blommaert:2024ymv,
  title = {The Dilaton Gravity Hologram of Double-Scaled {{SYK}}},
  author = {Blommaert, Andreas and Mertens, Thomas G. and Papalini, Jacopo},
  year = 2025,
  month = jun,
  journal = {Journal of High Energy Physics},
  volume = {06},
  number = {6},
  eprint = {2404.03535},
  primaryclass = {hep-th},
  pages = {050},
  issn = {1029-8479},
  doi = {10.1007/JHEP06(2025)050},
  urldate = {2026-12-14},
  archiveprefix = {arXiv}
}

@article{Blommaert:2025rgw,
  title = {Sphere Amplitudes and Observing the Universe's Size},
  author = {Blommaert, Andreas and Levine, Adam},
  year = 2026,
  month = jul,
  journal = {JHEP},
  volume = {07},
  eprint = {2505.24633},
  primaryclass = {hep-th},
  pages = {136},
  publisher = {arXiv},
  doi = {10.1007/JHEP07(2026)136},
  urldate = {2026-11-30},
  archiveprefix = {arXiv}
}

@article{Cavaglia:2016oda,
  title = {{{T\=T}}-Deformed {{2D Quantum Field Theories}}},
  author = {Cavagli{\`a}, Andrea and Negro, Stefano and Sz{\'e}cs{\'e}nyi, Istv{\'a}n M. and Tateo, Roberto},
  year = 2016,
  month = oct,
  journal = {Journal of High Energy Physics},
  volume = {10},
  number = {10},
  eprint = {1608.05534},
  primaryclass = {hep-th},
  pages = {112},
  issn = {1029-8479},
  doi = {10.1007/JHEP10(2016)112},
  urldate = {2026-12-21},
  archiveprefix = {arXiv}
}

@article{Chaudhuri:2024yau,
  title = {Finite Cut-off {{JT}} and {{Liouville}} Quantum Gravities on the Disk at One Loop},
  author = {Chaudhuri, Soumyadeep and Ferrari, Frank},
  year = 2025,
  month = jan,
  journal = {Journal of High Energy Physics},
  volume = {01},
  number = {1},
  eprint = {2404.03748},
  primaryclass = {hep-th},
  pages = {160},
  issn = {1029-8479},
  doi = {10.1007/JHEP01(2025)160},
  urldate = {2026-12-20},
  archiveprefix = {arXiv}
}

@article{Chen:2025jqm,
  title = {On the Phase of the de {{Sitter}} Density of States},
  author = {Chen, Yiming and Stanford, Douglas and Tang, Haifeng and Yang, Zhenbin},
  year = 2026,
  month = may,
  journal = {JHEP},
  volume = {05},
  eprint = {2511.01400},
  primaryclass = {hep-th},
  pages = {068},
  publisher = {arXiv},
  doi = {10.1007/JHEP05(2026)068},
  urldate = {2026-12-21},
  archiveprefix = {arXiv}
}

@misc{Chen:2026boh,
  title = {Negative Shocks versus Static Patch Holography},
  author = {Chen, Yiming and Stanford, Douglas and Tang, Haifeng and Yang, Zhenbin},
  year = 2026,
  month = jul,
  number = {arXiv:2607.14042},
  eprint = {2607.14042},
  primaryclass = {hep-th},
  publisher = {arXiv},
  doi = {10.48550/arXiv.2607.14042},
  urldate = {2026-11-08},
  archiveprefix = {arXiv}
}

@article{Coleman:2021nor,
  title = {De {{Sitter}} Microstates from {{$T\overline{T}$}} + {{$\Lambda$}}{$_2$} and the {{Hawking-Page}} Transition},
  author = {Coleman, Evan and Mazenc, Edward A. and Shyam, Vasudev and Silverstein, Eva and Soni, Ronak M. and Torroba, Gonzalo and Yang, Sungyeon},
  year = 2022,
  month = jul,
  journal = {Journal of High Energy Physics},
  volume = {07},
  number = {7},
  eprint = {2110.14670},
  primaryclass = {hep-th},
  pages = {140},
  issn = {1029-8479},
  doi = {10.1007/JHEP07(2022)140},
  urldate = {2025-03-24},
  archiveprefix = {arXiv}
}

@article{Collier:2025lux,
  title = {A Microscopic Realization of {{dS}}{$_{3}$}},
  author = {Collier, Scott and Eberhardt, Lorenz and M{\"u}hlmann, Beatrix},
  year = 2025,
  month = apr,
  journal = {SciPost Physics},
  volume = {18},
  number = {4},
  eprint = {2501.01486},
  primaryclass = {hep-th},
  pages = {131},
  issn = {2542-4653},
  doi = {10.21468/SciPostPhys.18.4.131},
  urldate = {2026-12-21},
  archiveprefix = {arXiv}
}

@article{Cotler:2024xzz,
  title = {Non-Perturbative de {{Sitter Jackiw-Teitelboim}} Gravity},
  author = {Cotler, Jordan and Jensen, Kristan},
  year = 2024,
  month = dec,
  journal = {JHEP},
  volume = {12},
  eprint = {2401.01925},
  primaryclass = {hep-th},
  pages = {016},
  publisher = {arXiv},
  doi = {10.1007/JHEP12(2024)016},
  urldate = {2026-12-21},
  archiveprefix = {arXiv}
}

@misc{Cui:2026bcd,
  title = {A de {{Sitter Anti-Scrambling Algebra}}},
  author = {Cui, Wentao and Kolchmeyer, David K.},
  year = 2026,
  month = jul,
  number = {arXiv:2607.13665},
  eprint = {2607.13665},
  primaryclass = {hep-th},
  publisher = {arXiv},
  doi = {10.48550/arXiv.2607.13665},
  urldate = {2026-12-20},
  archiveprefix = {arXiv}
}

@article{Dubovsky:2012wk,
  title = {Solving the {{Simplest Theory}} of {{Quantum Gravity}}},
  author = {Dubovsky, Sergei and Flauger, Raphael and Gorbenko, Victor},
  year = 2012,
  journal = {Journal of High Energy Physics},
  volume = {09},
  number = {9},
  eprint = {1205.6805},
  primaryclass = {hep-th},
  pages = {133},
  issn = {1029-8479},
  doi = {10.1007/JHEP09(2012)133},
  urldate = {2026-12-21},
  archiveprefix = {arXiv}
}

@article{Dubovsky:2017cnj,
  title = {Asymptotic Fragility, near {{AdS}}{$_2$} Holography and {{$T\overline{T}$}}},
  author = {Dubovsky, Sergei and Gorbenko, Victor and Mirbabayi, Mehrdad},
  year = 2017,
  month = sep,
  journal = {Journal of High Energy Physics},
  volume = {09},
  number = {9},
  eprint = {1706.06604},
  primaryclass = {hep-th},
  pages = {136},
  issn = {1029-8479},
  doi = {10.1007/JHEP09(2017)136},
  urldate = {2026-12-20},
  archiveprefix = {arXiv}
}

@article{Dubovsky:2018bmo,
  title = {{{$T\overline{T}$}} Partition Function from Topological Gravity},
  author = {Dubovsky, Sergei and Gorbenko, Victor and {Hern{\'a}ndez-Chifflet}, Guzm{\'a}n},
  year = 2018,
  month = sep,
  journal = {Journal of High Energy Physics},
  volume = {09},
  number = {9},
  eprint = {1805.07386},
  primaryclass = {hep-th},
  pages = {158},
  issn = {1029-8479},
  doi = {10.1007/JHEP09(2018)158},
  urldate = {2026-12-20},
  archiveprefix = {arXiv}
}

@article{Ferrari:2024kpz,
  title = {Jackiw-{{Teitelboim}} Gravity, Random Disks of Constant Curvature, Self-Overlapping Curves, and {{Liouville CFT}}{$_{1}$}},
  author = {Ferrari, Frank},
  year = 2025,
  month = mar,
  journal = {Phys. Rev. D},
  volume = {111},
  number = {6},
  eprint = {2402.08052},
  primaryclass = {hep-th},
  pages = {L061901},
  publisher = {arXiv},
  doi = {10.1103/PhysRevD.111.L061901},
  urldate = {2026-12-20},
  archiveprefix = {arXiv}
}

@article{Ferrari:2024ndr,
  title = {Random Disks of Constant Curvature: {{The}} Lattice Story},
  shorttitle = {Random {{Disks}} of {{Constant Curvature}}},
  author = {Ferrari, Frank},
  year = 2026,
  month = jan,
  journal = {Phys. Rev. D},
  volume = {113},
  number = {2},
  eprint = {2406.06875},
  primaryclass = {hep-th},
  pages = {026012},
  publisher = {arXiv},
  doi = {10.1103/3gb4-y8r8},
  urldate = {2026-12-20},
  archiveprefix = {arXiv}
}

@article{Freivogel:2005qh,
  title = {Inflation in {{AdS}}/{{CFT}}},
  author = {Freivogel, Ben and Hubeny, Veronika E. and Maloney, Alexander and Myers, Robert C. and Rangamani, Mukund and Shenker, Stephen},
  year = 2006,
  journal = {Journal of High Energy Physics},
  volume = {03},
  number = {03},
  eprint = {hep-th/0510046},
  pages = {007},
  issn = {1029-8479},
  doi = {10.1088/1126-6708/2006/03/007},
  urldate = {2026-12-20},
  archiveprefix = {arXiv}
}

@article{Galante:2023uyf,
  title = {Modave Lectures on de {{Sitter}} Space \& Holography},
  author = {Galante, Damian A.},
  year = 2023,
  month = jun,
  journal = {PoS},
  volume = {Modave2022},
  eprint = {2306.10141},
  primaryclass = {hep-th},
  pages = {003},
  publisher = {arXiv},
  doi = {10.22323/1.435.0003},
  urldate = {2026-04-16},
  archiveprefix = {arXiv}
}

@article{Gibbons:1977mu,
  title = {Cosmological {{Event Horizons}}, {{Thermodynamics}}, and {{Particle Creation}}},
  author = {Gibbons, G.W. and Hawking, S.W.},
  year = 1977,
  journal = {Phys. Rev. D},
  volume = {15},
  pages = {2738--2751},
  doi = {10.1103/PhysRevD.15.2738}
}

@article{Ginsparg:1982rs,
  title = {Semiclassical {{Perdurance}} of de {{Sitter Space}}},
  author = {Ginsparg, Paul H. and Perry, Malcolm J.},
  year = 1983,
  journal = {Nucl. Phys. B},
  volume = {222},
  pages = {245--268},
  doi = {10.1016/0550-3213(83)90636-3}
}

@article{Gorbenko:2018oov,
  title = {{{dS}}/{{dS}} and {{$T\overline{T}$}}},
  author = {Gorbenko, Victor and Silverstein, Eva and Torroba, Gonzalo},
  year = 2019,
  month = mar,
  journal = {JHEP},
  volume = {03},
  eprint = {1811.07965},
  primaryclass = {hep-th},
  pages = {085},
  publisher = {arXiv},
  doi = {10.1007/JHEP03(2019)085},
  urldate = {2025-03-24},
  archiveprefix = {arXiv}
}

@article{Griguolo:2021wgy,
  title = {Nonperturbative Effects and Resurgence in {{Jackiw-Teitelboim}} Gravity at Finite Cutoff},
  author = {Griguolo, Luca and Panerai, Rodolfo and Papalini, Jacopo and Seminara, Domenico},
  year = 2022,
  month = feb,
  journal = {Physical Review D},
  volume = {105},
  number = {4},
  eprint = {2106.01375},
  primaryclass = {hep-th},
  pages = {046015},
  issn = {2470-0010, 2470-0029},
  doi = {10.1103/PhysRevD.105.046015},
  urldate = {2026-07-07},
  archiveprefix = {arXiv}
}

@article{Griguolo:2025kpi,
  title = {A New Perspective on Dilaton Gravity at Finite Cutoff},
  author = {Griguolo, Luca and Papalini, Jacopo and Russo, Lorenzo and Seminara, Domenico},
  year = 2026,
  month = aug,
  journal = {JHEP},
  volume = {08},
  eprint = {2512.21774},
  primaryclass = {hep-th},
  pages = {197},
  publisher = {arXiv},
  doi = {10.1007/JHEP08(2026)197},
  urldate = {2026-06-23},
  archiveprefix = {arXiv}
}

@article{Gross:1982cv,
  title = {Instability of {{Flat Space}} at {{Finite Temperature}}},
  author = {Gross, D.J. and Perry, M.J. and Yaffe, L.G.},
  year = 1982,
  journal = {Phys. Rev. D},
  volume = {25},
  pages = {330--355},
  doi = {10.1103/PhysRevD.25.330}
}

@article{Gross:2019ach,
  title = {{{$T\overline{T}$}} in {{AdS}}{$_2$} and {{Quantum Mechanics}}},
  author = {Gross, David J. and Kruthoff, Jorrit and Rolph, Andrew and Shaghoulian, Edgar},
  year = 2020,
  month = jan,
  journal = {Phys. Rev. D},
  volume = {101},
  number = {2},
  eprint = {1907.04873},
  primaryclass = {hep-th},
  pages = {026011},
  publisher = {arXiv},
  doi = {10.1103/PhysRevD.101.026011},
  urldate = {2024-12-02},
  archiveprefix = {arXiv}
}

@article{Gross:2019uxi,
  title = {Hamiltonian Deformations in Quantum Mechanics, {{T\=T}}, and the {{SYK}} Model},
  author = {Gross, David J. and Kruthoff, Jorrit and Rolph, Andrew and Shaghoulian, Edgar},
  year = 2020,
  month = aug,
  journal = {Phys. Rev. D},
  volume = {102},
  number = {4},
  eprint = {1912.06132},
  primaryclass = {hep-th},
  pages = {046019},
  publisher = {arXiv},
  doi = {10.1103/PhysRevD.102.046019},
  urldate = {2024-12-02},
  archiveprefix = {arXiv}
}

@misc{Harlow:2026pwe,
  title = {Anti-Scrambling and Euclidean Folds from Observer Correlators in de {{Sitter}} Space},
  author = {Harlow, Daniel and Zhao, Ying},
  year = 2026,
  month = jul,
  number = {arXiv:2607.14215},
  eprint = {2607.14215},
  primaryclass = {hep-th},
  publisher = {arXiv},
  doi = {10.48550/arXiv.2607.14215},
  urldate = {2026-12-20},
  archiveprefix = {arXiv}
}

@article{Hartman:2018tkw,
  title = {Holography at Finite Cutoff with a {{T}}{$^2$} Deformation},
  author = {Hartman, Thomas and Kruthoff, Jorrit and Shaghoulian, Edgar and Tajdini, Amirhossein},
  year = 2019,
  month = mar,
  journal = {Journal of High Energy Physics},
  volume = {03},
  number = {3},
  eprint = {1807.11401},
  primaryclass = {hep-th},
  pages = {004},
  issn = {1029-8479},
  doi = {10.1007/JHEP03(2019)004},
  urldate = {2025-02-11},
  archiveprefix = {arXiv}
}

@article{Henneaux:1985nw,
  title = {Quantum {{Gravity}} in {{Two}}-Dimensions: {{Exact Solution}} of the {{Jackiw Model}}},
  shorttitle = {Quantum {{Gravity}} in {{Two Dimensions}}},
  author = {Henneaux, M.},
  year = 1985,
  journal = {Physical Review Letters},
  volume = {54},
  number = {10},
  pages = {959--962},
  publisher = {American Physical Society},
  doi = {10.1103/PhysRevLett.54.959},
  urldate = {2026-12-20}
}

@article{Iliesiu:2020zld,
  title = {{{JT}} Gravity at Finite Cutoff},
  author = {Iliesiu, Luca V. and Kruthoff, Jorrit and Turiaci, Gustavo J. and Verlinde, Herman},
  year = 2020,
  month = aug,
  journal = {SciPost Phys.},
  volume = {9},
  eprint = {2004.07242},
  primaryclass = {hep-th},
  pages = {023},
  publisher = {arXiv},
  doi = {10.21468/SciPostPhys.9.2.023},
  urldate = {2024-12-02},
  archiveprefix = {arXiv}
}

@article{Ivo:2025yek,
  title = {Physical Instabilities and the Phase of the {{Euclidean}} Path Integral},
  author = {Ivo, Victor and Maldacena, Juan and Sun, Zimo},
  year = 2026,
  month = apr,
  journal = {JHEP},
  volume = {04},
  eprint = {2504.00920},
  primaryclass = {hep-th},
  pages = {118},
  publisher = {arXiv},
  doi = {10.1007/JHEP04(2026)118},
  urldate = {2026-12-21},
  archiveprefix = {arXiv}
}

@misc{Kim:2026jvp,
  title = {Diagrammatic Rules for de {{Sitter}} Worldline Correlators: {{Some}} Positive News for Static Patch Observers},
  shorttitle = {Diagrammatic Rules for de {{Sitter}} Worldline Correlators},
  author = {Kim, Dongyeob and Marini, Tommaso and Tietto, Damiano and Verlinde, Herman and Xu, Jiuci},
  year = 2026,
  month = dec,
  number = {arXiv:2612.04480},
  eprint = {2612.04480},
  primaryclass = {hep-th},
  publisher = {arXiv},
  doi = {10.48550/arXiv.2612.04480},
  urldate = {2026-12-20},
  archiveprefix = {arXiv}
}

@misc{Koga:2026tqx,
  title = {Realization of de {{Sitter}} Spacetime in {{AdS}}/{{CFT}}},
  author = {Koga, Yasutaka and Murata, Keiju and Terashima, Seiji},
  year = 2026,
  month = oct,
  number = {arXiv:2610.27246},
  eprint = {2610.27246},
  primaryclass = {hep-th},
  publisher = {arXiv},
  doi = {10.48550/arXiv.2610.27246},
  urldate = {2026-12-20},
  archiveprefix = {arXiv}
}

@article{Maldacena:2019cbz,
  title = {Two Dimensional {{Nearly}} de {{Sitter}} Gravity},
  author = {Maldacena, Juan and Turiaci, Gustavo J. and Yang, Zhenbin},
  year = 2021,
  month = jan,
  journal = {JHEP},
  volume = {01},
  eprint = {1904.01911},
  primaryclass = {hep-th},
  pages = {139},
  publisher = {arXiv},
  doi = {10.1007/JHEP01(2021)139},
  urldate = {2025-01-27},
  archiveprefix = {arXiv}
}

@article{Maldacena:2024spf,
  title = {Real Observers Solving Some Imaginary Problems},
  author = {Maldacena, Juan},
  year = 2026,
  month = aug,
  journal = {Int. J. Mod. Phys. A},
  volume = {41},
  number = {26},
  eprint = {2412.14014},
  primaryclass = {hep-th},
  pages = {2647010},
  publisher = {arXiv},
  doi = {10.1142/s0217751x2647010x},
  urldate = {2026-12-14},
  archiveprefix = {arXiv}
}

@article{Maxfield:2020ale,
  title = {The Path Integral of {{3D}} Gravity near Extremality; or, {{JT}} Gravity with Defects as a Matrix Integral},
  author = {Maxfield, Henry and Turiaci, Gustavo J.},
  year = 2021,
  month = jan,
  journal = {Journal of High Energy Physics},
  volume = {01},
  number = {1},
  eprint = {2006.11317},
  primaryclass = {hep-th},
  pages = {118},
  issn = {1029-8479},
  doi = {10.1007/JHEP01(2021)118},
  urldate = {2026-11-27},
  archiveprefix = {arXiv}
}

@article{McGough:2016lol,
  title = {Moving the {{CFT}} into the Bulk with {{$T\overline{T}$}}},
  author = {McGough, Lauren and Mezei, M{\'a}rk and Verlinde, Herman},
  year = 2018,
  month = apr,
  journal = {JHEP},
  volume = {04},
  eprint = {1611.03470},
  primaryclass = {hep-th},
  pages = {010},
  publisher = {arXiv},
  doi = {10.1007/JHEP04(2018)010},
  urldate = {2025-02-11},
  archiveprefix = {arXiv}
}

@article{Mertens:2017mtv,
  title = {Solving the {{Schwarzian}} via the {{Conformal Bootstrap}}},
  author = {Mertens, Thomas G. and Turiaci, Gustavo J. and Verlinde, Herman L.},
  year = 2017,
  month = aug,
  journal = {Journal of High Energy Physics},
  volume = {08},
  number = {8},
  eprint = {1705.08408},
  primaryclass = {hep-th},
  pages = {136},
  issn = {1029-8479},
  doi = {10.1007/JHEP08(2017)136},
  urldate = {2026-12-20},
  archiveprefix = {arXiv}
}

@inproceedings{Muhlmann:2026oeh,
    author = {M{\"u}hlmann, Beatrix},
    title = "{Notes on de Sitter space}",
    eprint = "2609.19454",
    archivePrefix = "arXiv",
    primaryClass = "hep-th",
    month = "9",
    year = "2026"
}

@article{Narovlansky:2023lfz,
  title = {Double-Scaled {{SYK}} and de {{Sitter}} Holography},
  author = {Narovlansky, Vladimir and Verlinde, Herman},
  year = 2025,
  month = may,
  journal = {JHEP},
  volume = {05},
  eprint = {2310.16994},
  primaryclass = {hep-th},
  pages = {032},
  publisher = {arXiv},
  doi = {10.1007/JHEP05(2025)032},
  urldate = {2026-12-21},
  archiveprefix = {arXiv}
}

@article{Polchinski:1988ua,
  title = {The Phase of the Sum over Spheres},
  author = {Polchinski, Joseph},
  year = 2002,
  month = oct,
  journal = {Phys. Lett. B},
  volume = {219},
  pages = {89903870},
  doi = {10.1016/0370-2693(89)90387-0}
}

@article{Rosso:2020wir,
  title = {{{T\=T}} Deformation of Random Matrices},
  author = {Rosso, Felipe},
  year = 2021,
  month = jun,
  journal = {Physical Review D},
  volume = {103},
  number = {12},
  eprint = {2012.11714},
  primaryclass = {hep-th},
  pages = {126017},
  issn = {2470-0010, 2470-0029},
  doi = {10.1103/PhysRevD.103.126017},
  urldate = {2026-12-21},
  archiveprefix = {arXiv}
}

@misc{Saad:2019lba,
  title = {{{JT}} Gravity as a Matrix Integral},
  author = {Saad, Phil and Shenker, Stephen H. and Stanford, Douglas},
  year = 2019,
  month = mar,
  number = {arXiv:1903.11115},
  eprint = {1903.11115},
  primaryclass = {hep-th},
  publisher = {arXiv},
  doi = {10.48550/arXiv.1903.11115},
  urldate = {2026-12-07},
  archiveprefix = {arXiv}
}

@article{Shi:2025amq,
  title = {The Phase of the Gravitational Path Integral},
  author = {Shi, Xiaoyi and Turiaci, Gustavo J.},
  year = 2025,
  month = jul,
  journal = {JHEP},
  volume = {07},
  eprint = {2504.00900},
  primaryclass = {hep-th},
  pages = {047},
  publisher = {arXiv},
  doi = {10.1007/JHEP07(2025)047},
  urldate = {2026-12-21},
  archiveprefix = {arXiv}
}

@article{Silverstein:2024xnr,
  title = {Timelike-Bounded {{dS}}{$_4$} Holography from a Solvable Sector of the {{T}}{$^2$} Deformation},
  author = {Silverstein, Eva and Torroba, Gonzalo},
  year = 2025,
  month = mar,
  journal = {JHEP},
  volume = {03},
  eprint = {2409.08709},
  primaryclass = {hep-th},
  pages = {156},
  publisher = {arXiv},
  doi = {10.1007/JHEP03(2025)156},
  urldate = {2026-07-07},
  archiveprefix = {arXiv}
}

@article{Smirnov:2016lqw,
  title = {On Space of Integrable Quantum Field Theories},
  author = {Smirnov, F.A. and Zamolodchikov, A.B.},
  year = 2017,
  month = feb,
  journal = {Nuclear Physics B},
  volume = {915},
  eprint = {1608.05499},
  primaryclass = {hep-th},
  pages = {13948},
  issn = {05503213},
  doi = {10.1016/j.nuclphysb.2016.12.014},
  urldate = {2026-12-21},
  archiveprefix = {arXiv}
}

@article{Stanford:2017thb,
  title = {Fermionic {{Localization}} of the {{Schwarzian Theory}}},
  author = {Stanford, Douglas and Witten, Edward},
  year = 2017,
  month = oct,
  journal = {Journal of High Energy Physics},
  volume = {10},
  number = {10},
  eprint = {1703.04612},
  primaryclass = {hep-th},
  pages = {008},
  issn = {1029-8479},
  doi = {10.1007/JHEP10(2017)008},
  urldate = {2026-12-20},
  archiveprefix = {arXiv}
}

@misc{Stanford:2020qhm,
  title = {Finite-Cutoff {{JT}} Gravity and Self-Avoiding Loops},
  author = {Stanford, Douglas and Yang, Zhenbin},
  year = 2020,
  month = apr,
  number = {arXiv:2004.08005},
  eprint = {2004.08005},
  primaryclass = {hep-th},
  publisher = {arXiv},
  doi = {10.48550/arXiv.2004.08005},
  urldate = {2025-02-18},
  archiveprefix = {arXiv}
}

@article{Strominger:2001pn,
  title = {The {{dS}} / {{CFT}} Correspondence},
  author = {Strominger, Andrew},
  year = 2001,
  journal = {Journal of High Energy Physics},
  volume = {10},
  number = {10},
  eprint = {hep-th/0106113},
  pages = {034},
  issn = {1029-8479},
  doi = {10.1088/1126-6708/2001/10/034},
  urldate = {2026-06-19},
  archiveprefix = {arXiv}
}

@article{Susskind:2021dfc,
  title = {Black {{Holes Hint}} towards {{De Sitter Matrix Theory}}},
  author = {Susskind, Leonard},
  year = 2023,
  month = aug,
  journal = {Universe},
  volume = {9},
  number = {8},
  eprint = {2109.01322},
  primaryclass = {hep-th},
  pages = {368},
  publisher = {arXiv},
  doi = {10.3390/universe9080368},
  urldate = {2026-12-21},
  archiveprefix = {arXiv}
}

@article{Susskind:2021esx,
  title = {Entanglement and {{Chaos}} in {{De Sitter Space Holography}}: {{An SYK Example}}},
  shorttitle = {Entanglement and {{Chaos}} in {{De Sitter Holography}}},
  author = {Susskind, Leonard},
  year = 2021,
  month = nov,
  journal = {JHAP},
  volume = {1},
  number = {1},
  eprint = {2109.14104},
  primaryclass = {hep-th},
  pages = {1--22},
  publisher = {arXiv},
  doi = {10.22128/jhap.2021.455.1005},
  urldate = {2026-10-30},
  archiveprefix = {arXiv}
}

@article{Susskind:2021omt,
  title = {De {{Sitter Holography}}: {{Fluctuations}}, {{Anomalous Symmetry}}, and {{Wormholes}}},
  shorttitle = {De {{Sitter Holography}}},
  author = {Susskind, Leonard},
  year = 2021,
  month = nov,
  journal = {Universe},
  volume = {7},
  number = {12},
  eprint = {2106.03964},
  primaryclass = {hep-th},
  pages = {464},
  publisher = {arXiv},
  doi = {10.3390/universe7120464},
  urldate = {2026-06-19},
  archiveprefix = {arXiv}
}

@article{Susskind:2022dfz,
    author = "Susskind, Leonard",
    title = "{Scrambling in Double-Scaled SYK and De Sitter Space}",
    eprint = "2205.00315",
    archivePrefix = "arXiv",
    primaryClass = "hep-th",
    month = "4",
    year = "2022"
}

@article{Svesko:2022txo,
  title = {Quasi-Local Energy and Microcanonical Entropy in Two-Dimensional Nearly de {{Sitter}} Gravity},
  author = {Svesko, Andrew and Verheijden, Evita and Verlinde, Erik P. and Visser, Manus R.},
  year = 2022,
  month = aug,
  journal = {Journal of High Energy Physics},
  volume = {08},
  number = {8},
  eprint = {2203.00700},
  primaryclass = {hep-th},
  pages = {075},
  issn = {1029-8479},
  doi = {10.1007/JHEP08(2022)075},
  urldate = {2025-02-11},
  archiveprefix = {arXiv}
}

@article{Taylor:2018xcy,
  title = {{{T\=T}} Deformations in General Dimensions},
  author = {Taylor, Marika},
  year = 2023,
  journal = {Adv. Theor. Math. Phys.},
  volume = {27},
  number = {1},
  eprint = {1805.10287},
  primaryclass = {hep-th},
  pages = {37--63},
  publisher = {arXiv},
  doi = {10.4310/ATMP.2023.v27.n1.a2},
  urldate = {2026-12-21},
  archiveprefix = {arXiv}
}

@article{Torroba:2022jrk,
  title = {$T\overline{T}$ + {{$\Lambda$}}{$_2$} from a 2d Gravity Path Integral},
  author = {Torroba, Gonzalo},
  year = 2023,
  month = jan,
  journal = {Journal of High Energy Physics},
  volume = {01},
  number = {1},
  eprint = {2212.04512},
  primaryclass = {hep-th},
  pages = {163},
  issn = {1029-8479},
  doi = {10.1007/JHEP01(2023)163},
  urldate = {2026-12-06},
  archiveprefix = {arXiv}
}

@article{Turiaci:2020fjj,
  title = {{{2D}} Dilaton-Gravity, Deformations of the Minimal String, and Matrix Models},
  author = {Turiaci, Gustavo J. and Usatyuk, Mykhaylo and Weng, Wayne W.},
  year = 2021,
  month = sep,
  journal = {Classical and Quantum Gravity},
  volume = {38},
  number = {20},
  eprint = {2011.06038},
  primaryclass = {hep-th},
  pages = {204001},
  issn = {0264-9381, 1361-6382},
  doi = {10.1088/1361-6382/ac25df},
  urldate = {2026-12-15},
  archiveprefix = {arXiv}
}

@article{Witten:2020wvy,
  title = {Matrix {{Models}} and {{Deformations}} of {{JT Gravity}}},
  author = {Witten, Edward},
  year = 2020,
  month = dec,
  journal = {Proceedings of the Royal Society A: Mathematical, Physical and Engineering Sciences},
  volume = {476},
  number = {2244},
  eprint = {2006.13414},
  primaryclass = {hep-th},
  pages = {20200582},
  issn = {1364-5021, 1471-2946},
  doi = {10.1098/rspa.2020.0582},
  urldate = {2026-12-07},
  archiveprefix = {arXiv}
}

@misc{Zamolodchikov:2004ce,
  title = {Expectation Value of Composite Field {{T \=T}} in Two-Dimensional Quantum Field Theory},
  author = {Zamolodchikov, Alexander B.},
  year = 2004,
  month = jan,
  number = {arXiv:hep-th/0401146},
  eprint = {hep-th/0401146},
  publisher = {arXiv},
  doi = {10.48550/arXiv.hep-th/0401146},
  urldate = {2026-12-21},
  archiveprefix = {arXiv}
}

@article{York:1986it,
    author = "York, Jr., James W.",
    title = "{Black hole thermodynamics and the Euclidean Einstein action}",
    doi = "10.1103/PhysRevD.33.2092",
    journal = "Phys. Rev. D",
    volume = "33",
    pages = "2092--2099",
    year = "1986"
}

@misc{Blommaert:talk2026,
author       = "Blommaert, Andreas",
title        = "{Timelike Liouville Quantum Mechanics and the anti-Schwarzian}",
howpublished = "Talk at the Workshop on Quantum Aspects of Spacetime (Qubit 2026), Institute for Advanced Study, Princeton",
month        = dec,
year         = "2026",
note         = "\url{https://www.ias.edu/sns/speakers-and-titles-qubit-2026}"}
\bibliographystyle{JHEP}

\end{document}